\documentclass[11pt,letterpaper]{article}
\usepackage[margin=.9in]{geometry}
\usepackage[T1]{fontenc}
\usepackage{lmodern,microtype,amsmath,amssymb}
\usepackage{graphicx}
\usepackage[export]{adjustbox}
\usepackage{booktabs,flafter,multirow}
\usepackage[font=small]{caption}
\usepackage[numbers,sort&compress]{natbib}

\usepackage{xurl}
\usepackage[hidelinks,pdfusetitle]{hyperref}
\providecommand{\doi}[1]{doi: \href{https://doi.org/#1}{\begingroup\urlstyle{rm}\nolinkurl{#1}\endgroup}}

\newcommand{\pym}{PyMatching}
\usepackage{array}

\usepackage{xr}
\IfFileExists{supplementary.aux}{%
  \externaldocument[si-][nocite]{supplementary}%
}{%
  \newlabel{si-sec:local-termination-handoff}{{S1}{}{}{section.1}{supplementary.pdf}}%
  \newlabel{si-sec:fpga-networks}{{S2}{}{}{section.2}{supplementary.pdf}}%
  \newlabel{si-fig:networks}{{S1}{}{}{figure.caption.1}{supplementary.pdf}}%
  \newlabel{si-sec:fpga-implementation}{{S3}{}{}{section.3}{supplementary.pdf}}%
  \newlabel{si-sec:circuits}{{S4}{}{}{section.4}{supplementary.pdf}}%
  \newlabel{si-sec:width-sweep-design}{{S5}{}{}{section.5}{supplementary.pdf}}%
  \newlabel{si-sec:matching-state-ablation}{{S6}{}{}{section.6}{supplementary.pdf}}%
  \newlabel{si-sec:decoder-comparison}{{S7}{}{}{section.7}{supplementary.pdf}}%
  \newlabel{si-sec:branch-statistics}{{S8}{}{}{section.8}{supplementary.pdf}}%
  \newlabel{si-tab:helios-board}{{S5}{}{}{table.caption.6}{supplementary.pdf}}%
  \newlabel{si-tab:micro-blossom-comparison}{{S6}{}{}{table.caption.7}{supplementary.pdf}}%
}

\title{\bfseries Low-latency surface-code decoding on an FPGA with local sparse matching and neural network fallback}

\newcommand{\AuthorOne}{Ziqi Li}
\newcommand{\AuthorTwo}{Yuqing Wang}
\newcommand{\AuthorThree}{Angrui Du}
\newcommand{\AuthorFour}{Yujia Wu}
\newcommand{\AuthorFive}{Wenjun Zhang}
\newcommand{\AuthorSix}{Wenlan Chen}
\newcommand{\EmailFive}{zhangwenjun@qosmos.cn}
\newcommand{\EmailSix}{cwlaser@mail.tsinghua.edu.cn}

\author{%
  \begin{minipage}{0.96\textwidth}
    \centering
    \large
    \AuthorOne\textsuperscript{1,4}, \AuthorTwo\textsuperscript{1,4},
    \AuthorThree\textsuperscript{1,4}, \AuthorFour\textsuperscript{1,4},\\
    \AuthorFive\textsuperscript{2,4,}\thanks{\href{mailto:\EmailFive}{\EmailFive}},
    and \AuthorSix\textsuperscript{1,3,4,}\thanks{\href{mailto:\EmailSix}{\EmailSix}}\\[5pt]
    \small\itshape
    \textsuperscript{1}Department of Physics and State Key Laboratory of Low Dimensional Quantum Physics, Tsinghua University, Beijing, 100084, China\\
    \textsuperscript{2}Qosmos Technology Co., Ltd, Beijing, 100176, China\\
    \textsuperscript{3}Beijing Academy of Quantum Information Sciences, Beijing, 100193, China\\
    \textsuperscript{4}Beijing Key Laboratory of Cold Atom Quantum Computation, Tsinghua University, Beijing, 100084, China
  \end{minipage}%
}

\hypersetup{pdfauthor={\AuthorOne, \AuthorTwo, \AuthorThree, \AuthorFour, \AuthorFive, \AuthorSix}}
\date{}

\begin{document}
\maketitle

\begin{abstract}
Quantum error correction with mid-circuit feedback requires decoders that are both fast and accurate. We present a hybrid surface-code decoder in which a simple local sparse matcher resolves most syndromes and a compact neural network decodes the rest. The network receives the matcher's intermediate state, which allows much smaller networks to approach the accuracy of minimum-weight perfect matching (MWPM) on the hardest records: at code distance \(d=7\), a network with 0.8 million parameters is more accurate than detector-only networks with up to 251 million. On a field-programmable gate array (FPGA) at physical noise strength \(p=0.001\), the decoder reaches mean latencies of 9--59\,ns for \(d=3,5,7\). This is 1.7--4.5\(\times\) lower than SpinalHelios on the same device and an estimated 4.7--18\(\times\) lower than Micro Blossom, with a logical error probability close to that of MWPM.
\end{abstract}

\section{Introduction}

Fault-tolerant quantum computation relies on quantum error correction (QEC) to protect logical information from physical noise~\cite{shor1995,shor1996,fowler2012}. When an operation depends on a logical measurement, the controller must wait for the decoder before it can proceed, and qubits accumulate further errors while they wait~\cite{skoric2023}. Experiments with neutral atoms, superconducting circuits, and trapped ions now demonstrate logical error suppression and measurement-based feedback~\cite{bluvstein2024,bluvstein2026,google2025,caune2026,ryananderson2021,lavasani2026}. The time needed to reach a reliable logical decision is therefore becoming an experimental constraint.

In the surface code, repeated stabilizer measurements produce detection events, from which a decoder infers whether the logical state has been flipped~\cite{dennis2002,fowler2012}. Hardware decoders on field-programmable gate arrays (FPGAs) face a trade-off between speed and accuracy. Union--Find and clustering decoders such as Helios~\cite{delfosse2021,liyanage2024,liu2026riscq,ziad2025,barber2025collision} grow clusters with simple local rules and are fast, but they are less accurate than weighted minimum-weight perfect matching (MWPM). Micro Blossom implements MWPM in hardware~\cite{wu2025} and inherits its accuracy. Most syndromes need only a few local pairings, but rare complicated ones require revising earlier pairings and contracting and expanding odd cycles (blossoms)~\cite{higgott2025,wu2023fusion}. Supporting these operations requires a processor alongside the accelerator, and the decoding time grows on difficult syndromes.

Neural decoders offer a different route~\cite{baireuther2018,varsamopoulos2018feedforward,bausch2024alphaqubit}. A feedforward network executes a fixed sequence of operations, which suits FPGA implementation~\cite{overwater2022,zhang2023,yang2026}. Large networks such as AlphaQubit can surpass MWPM~\cite{bausch2024alphaqubit}, but they are far too large for submicrosecond hardware inference. A network small enough for an FPGA must learn from raw detection events how they combine into likely faults, and reaching MWPM accuracy this way becomes difficult as the code distance grows.

Hierarchical decoders, predecoders, and decoder switching reduce the average work by treating simple and complicated records differently~\cite{delfosse2020,smith2023predecoder,ravi2023clique,alavisamani2024,caune2023partial,chamberland2023,toshio2025,varsamopoulos2020}. We build on this idea, with one difference. When a restricted matcher stops partway through a record, it has already paired nearby events and located the events it could not explain. Rather than discarding this work, we pass it to the neural network.

Here we introduce a hybrid FPGA decoder that combines local sparse matching (LSM) with a neural fallback. The work makes three contributions.
First, we propose a hybrid architecture in which LSM uses only a few local matching operations, with no blossom handling and a fixed cycle budget. Common blocks finish in a few clock cycles, and the blocks LSM cannot resolve go to a network whose inference schedule is fixed.
Second, paired ablations show that the intermediate matching state improves neural decoding accuracy at fixed network size. In a separate width sweep at \(d=7\), the deployed network outperforms every detector-only network tested on the same locally rejected blocks, including one with over 300 times as many parameters.
Third, we implement the decoder on an FPGA at code distances \(d=3,5,7\). At low noise, we measure a lower mean latency than for SpinalHelios on the same FPGA and a logical error probability close to that of MWPM. In a separate comparison using the Micro Blossom gate schedule, register-transfer-level simulations predict lower mean latencies for the adapted hybrid decoder than those reported for Micro Blossom in streaming mode.

\section{Results}
\label{sec:results}
\subsection{Principle of operation}
\label{sec:poo}

\begin{figure}[!tp]
\centering
\includegraphics[width=\linewidth]{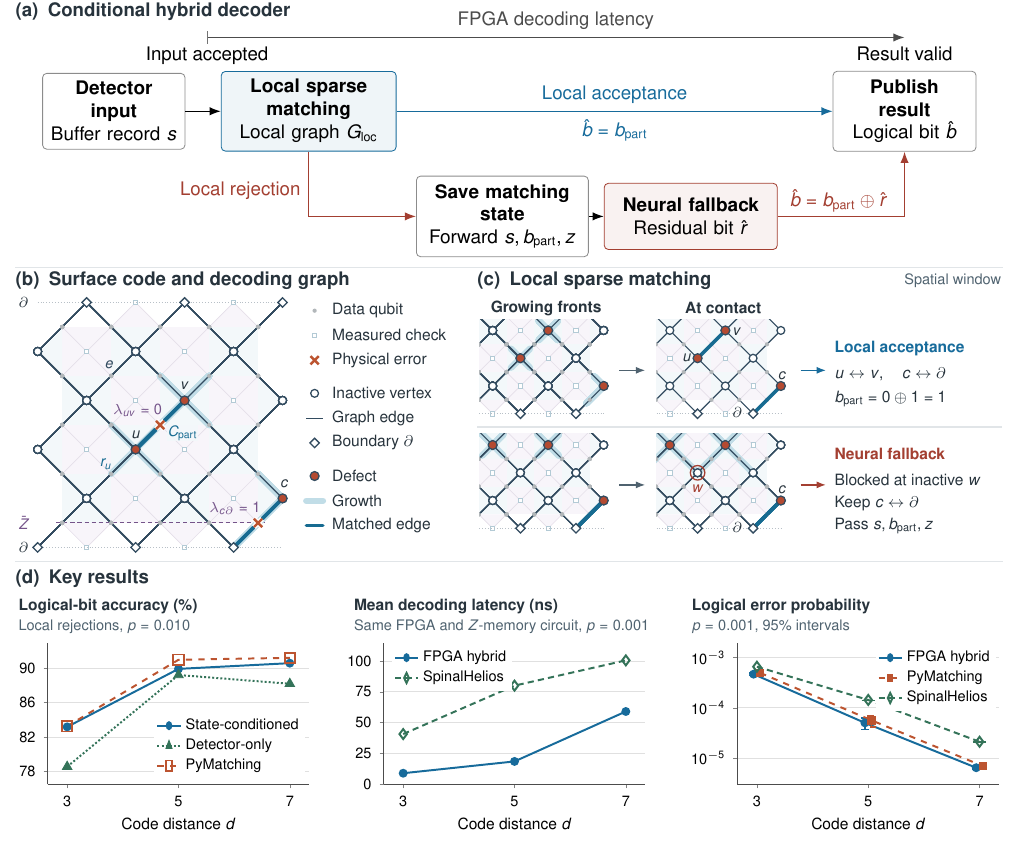}
\caption{\textbf{Hybrid decoder and key results.}
\textbf{(a)} The timer runs from acceptance of a detector record to a valid logical prediction. On local acceptance, the decoder returns the parity \(b_{\rm part}\) of the matched edges without neural inference. On local rejection, the network predicts a residual flip \(\hat r\).
\textbf{(b)} Spatial view of a rotated surface code and its decoding graph. Crosses mark illustrative physical faults, which the decoder does not see. Pale blue segments show growth. Thick edges form the partial matching \(C_{\rm part}\). Only one of the two matched edges flips the logical readout \(\bar Z\).
\textbf{(c)} Direct matches complete the upper example. In the lower example, growth stops at the inactive vertex \(w\), and the boundary match is kept. Time-like edges and the additional tree operations at \(d=7\) are omitted.
\textbf{(d)} Left, logical-bit accuracy on the same locally rejected blocks at \(p=0.010\) for the deployed network, the detector-only network closest to it in parameter count, and \pym{}. Center and right, mean decoding latency and logical error probability per block at \(p=0.001\) for the hybrid decoder and SpinalHelios, both tested on the same FPGA with the same \(Z\)-memory circuit at each distance. \pym{} provides the accuracy reference. Hybrid and \pym{} intervals are \(\pm1.96\) standard errors. SpinalHelios intervals are 95\% confidence intervals. Hybrid points use one paired sample per distance (Fig.~\ref{fig:results}(c)).}
\label{fig:principle_of_operation}
\end{figure}

The decoder is built on a simple observation. At low noise, most detection events come from isolated faults and can be paired with a neighbor in a few clock cycles. The few blocks that require further processing dominate the latency tail and account for a disproportionate share of logical errors. We therefore divide the work between two stages (Fig.~\ref{fig:principle_of_operation}(a)). LSM handles the common blocks with a small set of parallel matching operations. When LSM cannot finish, a neural network uses the saved matching state to predict whether to flip the tentative logical bit obtained from the partial matching.

We consider a rotated surface-code memory experiment that stores a logical \(Z\) eigenstate. A block comprises \(d\) noisy rounds of stabilizer measurements and a noisy final data-qubit readout. The decoder outputs one bit \(\hat b\), its prediction of whether faults have flipped the logical readout. We denote the true flip by \(b\). Predicting this single bit lets the network decide the logical outcome without reconstructing every physical fault.

Figure~\ref{fig:principle_of_operation}(b) shows the decoding graph. A detector compares a parity of measurement outcomes with its value in a noiseless quantum circuit, and the detector record \(s\) contains one bit per detector. Following the notation of Sparse Blossom~\cite{higgott2025}, we write the local graph as \(G_{\rm loc}=(V\cup\{\partial\},E)\). A vertex \(u\in V\) with \(s_u=1\) carries a detection event, or \emph{defect}. A vertex with \(s_u=0\) is \emph{inactive}. In the detector error model, each edge \(e\in E\) represents a possible fault in the quantum circuit~\cite{gidney2021,pymatching}. It connects two detectors, or one detector and the virtual boundary \(\partial\). The edge has an integer cost \(w_e\) derived from the fault probability and a binary label \(\lambda_e\) that indicates whether the fault flips the logical readout \(\bar Z\). To keep the hardware small, LSM retains only the \(Z\)-check detectors relevant to \(\bar Z\) (Supplementary Section~\ref{si-sec:fpga-implementation}). The network, by contrast, receives the full record, including the \(X\)-check detectors. Let \(C_{\rm part}\) be the set of matched edges. Their contribution to the logical flip is
\begin{equation}
 b_{\rm part}=\bigoplus_{e\in C_{\rm part}}\lambda_e ,
 \label{eq:parity}
\end{equation}
where \(\oplus\) denotes addition modulo two. In Fig.~\ref{fig:principle_of_operation}(b), \(\lambda_{uv}=0\) and \(\lambda_{c\partial}=1\), so \(b_{\rm part}=1\).

LSM follows the growth rule of blossom-based matching~\cite{higgott2025,wu2023fusion,wu2025}. A region grows from each unmatched defect, and two regions make contact when their radii add up to the cost of the edge between them. In the upper example of Fig.~\ref{fig:principle_of_operation}(c), two adjacent defects are paired and a third is matched to the boundary, so the block is accepted locally. The lower example shows the restriction that keeps LSM local: growth may not pass through an inactive vertex. Pairing the two remaining defects would require growth through \(w\), so LSM stops. It keeps the boundary match in \(b_{\rm part}\) and hands off the block. This restriction is what makes the hardware simple. On the FPGA, the edge logic compares the sum of the two endpoint radii with the edge cost, so no region has to be tracked across several vertices.

At \(d=3,5\), LSM performs only direct pairings and boundary matches. At \(d=7\), it can also revise earlier pairings along short alternating paths (Methods). No implementation contracts or expands blossoms, and each has a fixed limit on the number of clock cycles. On rejection, the network receives \(s\) and an encoding \(z\) of the matching state, which includes \(b_{\rm part}\), the positions of unresolved defects, and the progress of the search. It predicts the residual \(r=b\oplus b_{\rm part}\), and the decoder outputs \(\hat b=b_{\rm part}\oplus\hat r\).

Figure~\ref{fig:principle_of_operation}(d) summarizes the main results. On blocks that LSM rejects, the deployed networks are more accurate than detector-only networks of the same size and come close to \pym{}. On the FPGA, the hybrid decoder has lower mean latency than SpinalHelios at every distance, and its logical error probability is lower than that of SpinalHelios and close to that of \pym{}. The following sections explain where these results come from.

\subsection{Local acceptance and concentration of logical errors}
\label{sec:fpga-results}

We implemented both stages on a Virtex UltraScale+ VU13P FPGA, with the local matcher clocked at 256, 240, and 184.6\,MHz for \(d=3,5,7\). We used Stim~\cite{gidney2021} to simulate rotated surface-code \(Z\)-memory circuits under a circuit-level noise model and supplied the detector records to the FPGA. Each block was timed from acceptance of the complete record to publication of the logical bit, including all internal transfers. We timed \(10^5\) directly sampled blocks at each operating point (Supplementary Sections~\ref{si-sec:fpga-implementation} and~\ref{si-sec:circuits}). At \(p=0.001\), LSM resolved nearly all blocks without waiting for a neural prediction, keeping the mean decoding latency low. The local acceptance rates at \(d=3,5,7\) were 99.0\%, 97.9\%, and 98.8\%, respectively. The corresponding mean latencies were 8.98, 18.5, and 59.1\,ns.

\begin{figure}[!htb]
\centering
\includegraphics[width=\linewidth]{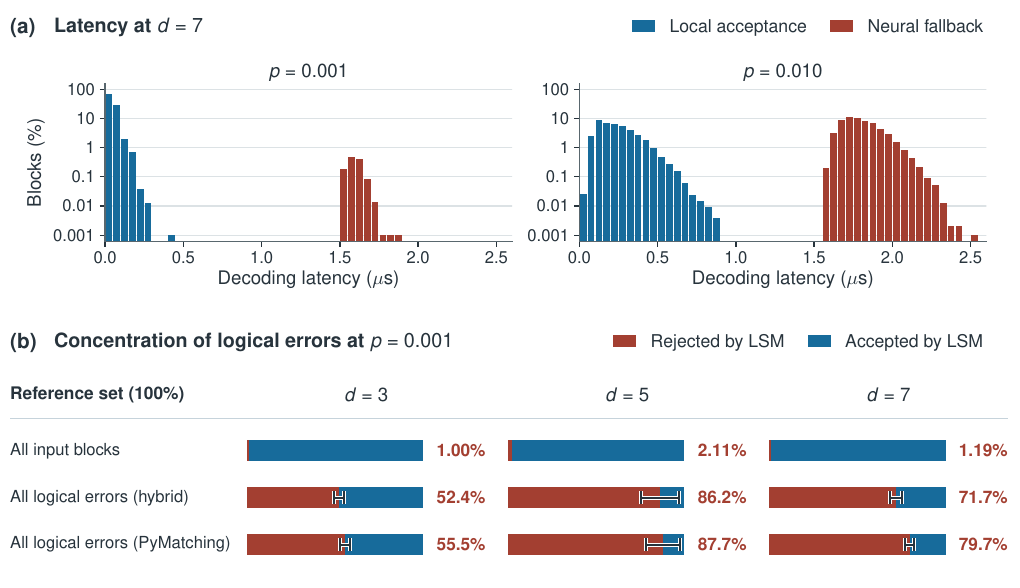}
\caption{\textbf{Conditional execution separates fast common blocks from rare error-prone blocks.}
\textbf{(a)} Measured decoding latency at \(d=7\). Each 50~ns bin gives the percentage of all blocks at the indicated noise level. Colors distinguish local acceptance from neural fallback.
\textbf{(b)} At \(p=0.001\), the red segments and labels show the fraction of inputs rejected by LSM (top) and the fraction of logical errors that occur on rejected blocks for the hybrid decoder (middle) and \pym{} (bottom). Blue segments show the complementary fractions for accepted blocks. Each bar totals 100\%. The top row uses direct sampling. The lower rows use paired predictions on a separate importance-weighted sample. Horizontal error bars show approximate 95\% confidence intervals. Supplementary Section~\ref{si-sec:branch-statistics} gives the estimators and the latency distributions at all distances.}
\label{fig:latency-distributions}
\end{figure}

The two peaks in the latency distribution at \(d=7\) correspond to locally accepted and rejected blocks (Fig.~\ref{fig:latency-distributions}(a)). Let \(q\) be the fraction of blocks sent to the network and let \(\overline T_{\rm A}\) and \(\overline T_{\rm R}\) be the mean total latencies of accepted and rejected blocks, respectively. The mean latency over all blocks is
\begin{equation}
 \overline T=(1-q)\overline T_{\rm A}+q\overline T_{\rm R}.
 \label{eq:mixture}
\end{equation}
At \(d=7\), accepted blocks took 40.6\,ns on average. Rejected blocks took 1.60\,\(\mu\)s on average. They made up 1.19\% of the inputs and contributed 18.9\,ns (32\%) to the overall mean. The common branch is fast because LSM commits all eligible pairs at a contact together, in three clock cycles at \(d=3,5\) and four at \(d=7\).

Blocks with no defects in the local graph return in two clock cycles. These blocks do not explain the low mean on their own. At \(d=7\), 73.0\% of blocks contain at least one local defect. LSM still accepted 98.4\% of these, and their mean latency was 76.9\,ns.

At low noise, most logical errors occurred on the few blocks that LSM rejected. To quantify this concentration, we estimated the logical error probability per block, \(P_{\rm L}=\Pr(\hat b\ne b)\), using a separate importance-weighted sample of \(10^5\) FPGA inputs at each operating point. We evaluated floating-point MWPM, implemented in \pym{}~\cite{pymatching,higgott2025}, on the same inputs. For both decoders, we used the LSM decision to partition the sample and the same weights to estimate each subset's contribution to \(P_{\rm L}\). At \(p=0.001\), LSM rejected 1.00--2.11\% of inputs across the three distances (Fig.~\ref{fig:latency-distributions}(b), top~row). These blocks accounted for 52.4--86.2\% of the hybrid decoder's logical errors (middle row). Even for \pym{}, which completes a full matching on every block, 55.5--87.7\% of logical errors occurred on these blocks (bottom row).

LSM identifies high-risk syndromes and directs neural inference to them. At \(d=7\) and \(p=0.001\), the local and neural branches contributed an estimated 1.81 and 4.60 logical errors per million input blocks, respectively. For \pym{}, the same two subsets contributed 1.40 and 5.52 errors per million inputs (Supplementary Section~\ref{si-sec:branch-statistics}). LSM rejected only 1.19\% of inputs, yet these blocks accounted for 71.7\% of the hybrid decoder's logical errors. A rejected block was therefore about 60 times as likely to yield a logical error as a block drawn at random from the full input distribution. 

\subsection{Compact neural decoders through matching-state reuse}
\label{sec:experiments}

\begin{figure}[!htb]
\centering
\includegraphics[width=\linewidth]{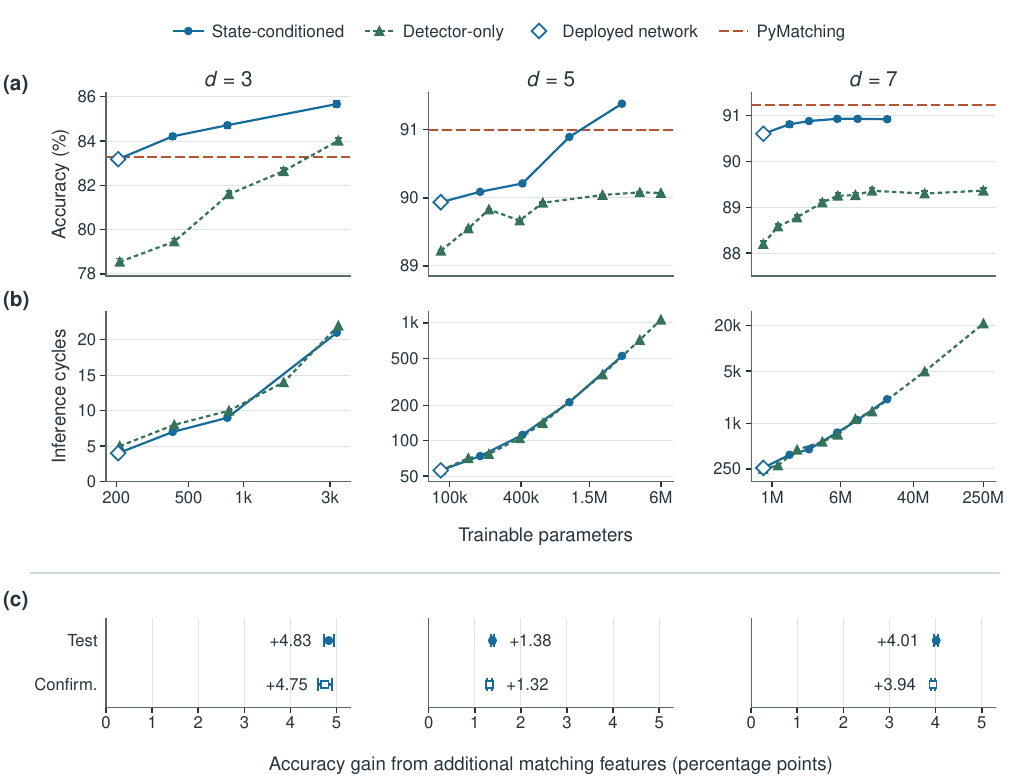}
\caption{\textbf{Network size, inference cost, and the effect of matching state.}
Columns correspond to \(d=3,5,7\). All tests use locally rejected blocks at \(p=0.010\).
\textbf{(a)} Logical-bit accuracy as a function of the number of trainable parameters. Vertical scales differ between distances. \pym{} is evaluated on the same records at each distance. Error bars are 95\% Wilson intervals.
\textbf{(b)} Neural inference cycles for the same networks. Open diamonds mark the three deployed networks, whose cycle counts were measured. Other counts are estimates at the same arithmetic budget. Cycle axes for \(d=5,7\) are logarithmic.
\textbf{(c)} Paired ablation at fixed architecture. Points show the mean gain over three training pairs on test and independent confirmation records. Bars show paired 95\% intervals over records, conditional on the trained pairs.}
\label{fig:neural-width-tradeoff}
\end{figure}

The matching state lets a compact network reuse the classical computation performed by LSM. For fixed matching rules, the state \(z\) is a deterministic function of the detector record \(s\) and carries no additional quantum measurement information. Two partial matchings with the same parity \(b_{\rm part}\) can nevertheless leave different defects unresolved. At \(d=7\), for example, matched flags indicate which defects LSM has paired, residual check bits locate unresolved defects, and vertex radii record how far the search has progressed. The network uses these features to decide whether to flip \(b_{\rm part}\).

To determine how much network capacity is needed to approach MWPM accuracy on locally rejected blocks, we varied the widths of two families of 8-bit networks. Detector-only networks predict \(b\) from the detector record alone. State-conditioned networks also receive \(z\) and predict \(r\). Both families were trained and tested on the same locally rejected blocks at \(p=0.010\), where such blocks are common. All networks and \pym{} were scored in software on the same held-out records. In our circuit-level noise model, \(p\) is the probability of depolarization after each Clifford gate and of each reset or measurement flip, and data qubits are depolarized with probability \(p/10\) before each round.

At each code distance, the deployed state-conditioned network was more accurate than the detector-only network closest to it in parameter count (Fig.~\ref{fig:neural-width-tradeoff}(a)). The deployed networks had 205, 84,193, and 794,725 parameters at \(d=3,5,7\), respectively. Their accuracy gains over the detector-only models were 4.64, 0.71, and 2.40 percentage points. The deployed networks scored 0.08, 1.06, and 0.62 percentage points below \pym{}, which achieved 83.26\%, 90.99\%, and 91.22\% accuracy.

Widening the detector-only networks narrowed the accuracy gap but increased the estimated number of inference cycles (Fig.~\ref{fig:neural-width-tradeoff}(a,b)). At \(d=5\), the smallest state-conditioned network in the sweep to exceed 90\% accuracy had 181k parameters and required an estimated 74 inference cycles. The smallest detector-only network to reach this threshold required 1.94 million parameters and an estimated 365 cycles, about ten times as many parameters and five times as many cycles. Detector-only accuracy then leveled off near 90.1\% up to 6.0 million parameters. At \(d=7\), none of the detector-only networks matched the deployed 795k-parameter network. Even with 251 million parameters, the best detector-only model reached 89.36\% accuracy, 1.24 percentage points below the deployed model. Wider state-conditioned networks exceeded \pym{} on these records at \(d=3\) and 5 (85.67\% and 91.38\%) but leveled off at 90.92\% at \(d=7\). The cycle estimates assume a fixed budget of digital signal processing (DSP) blocks at each distance and sufficient on-chip weight storage (Supplementary Section~\ref{si-sec:width-sweep-design}).

A paired ablation showed that matching features beyond the partial logical parity \(b_{\rm part}\) improved accuracy at all three distances (Fig.~\ref{fig:neural-width-tradeoff}(c)). The width sweep varied both the inputs and the prediction target. To isolate the contribution of the additional features, we trained three pairs of networks for each deployed architecture. The two networks in each pair shared the same initialization, quantization, minibatch order, and training schedule. Both received \(s\) and \(b_{\rm part}\) and predicted \(r\). One network received all matching features. In the other, we set the additional features to zero throughout training and inference. Including these features increased mean accuracy by 4.83, 1.38, and 4.01 percentage points at \(d=3,5,7\), respectively. An independent confirmation set yielded similar gains (Supplementary Section~\ref{si-sec:matching-state-ablation}).

\subsection{Accuracy of the complete decoder}
\label{sec:noise}

\begin{figure}[!htb]
\centering
\includegraphics[width=\linewidth]{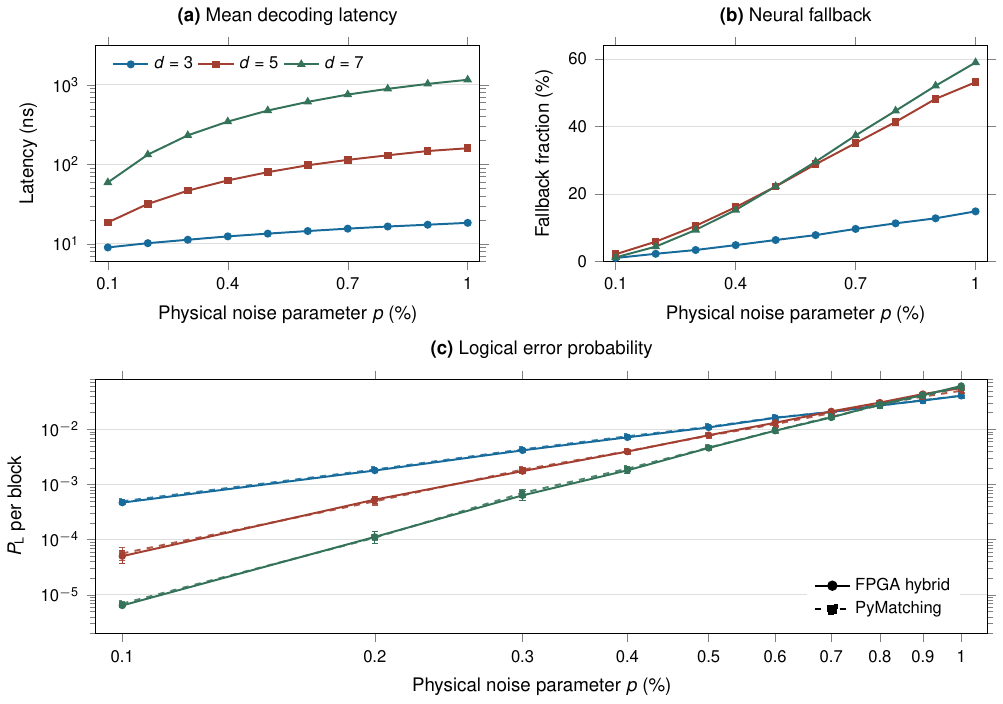}
\caption{\textbf{Dependence on circuit-level noise strength.}
\textbf{(a)} Mean decoding latency and \textbf{(b)} fraction of blocks sent to the network, measured on the FPGA with directly sampled blocks.
\textbf{(c)} Logical error probability per block for the deployed hybrid decoder (solid lines) and floating-point \pym{} (dashed lines). Colors identify code distance throughout. Each comparison uses identical weighted inputs. Error bars show \(\pm1.96\) standard errors. Both axes in \textbf{(c)} are logarithmic.}
\label{fig:results}
\end{figure}

Because LSM accepts the easy blocks and the network decodes the hard ones nearly as well as MWPM, the whole decoder remains close to MWPM at low noise (Fig.~\ref{fig:results}(c)). At \(p=0.001\), the hybrid logical error probabilities are \((4.69\pm0.27)\times10^{-4}\), \((5.02\pm1.30)\times10^{-5}\), and \((6.41\pm0.44)\times10^{-6}\) at \(d=3,5,7\). \pym{} gives \((4.96\pm0.28)\times10^{-4}\), \((5.63\pm1.48)\times10^{-5}\), and \((6.92\pm0.42)\times10^{-6}\) on the same inputs, with uncertainties of 1.96 standard errors. Increasing \(d\) from 3 to 7 reduces the hybrid \(P_{\rm L}\) by a factor of 73.

We kept the edge weights and network parameters fixed while increasing \(p\) to 0.010 (Fig.~\ref{fig:results}(a,b)). More blocks then contain clusters of nearby faults that LSM cannot resolve. At \(d=7\), 59.0\% of blocks reached the network, and the mean latency rose to 1.16\,\(\mu\)s, although the network itself still ran for the same number of cycles. At this noise strength the network must decode a much larger and harder share of the workload, and the hybrid \(P_{\rm L}\) exceeded that of \pym{} by 11.5\% at \(d=5\) and 5.6\% at \(d=7\). At \(d=3\) the paired difference was consistent with zero.

\subsection{Comparison with other FPGA decoders}
\label{sec:benchmarks}

We compared the hybrid decoder at \(p=0.001\) with two FPGA decoders that represent the two sides of the speed--accuracy trade-off. SpinalHelios is the SpinalHDL implementation of the Helios Union--Find decoder used in RISC-Q~\cite{liyanage2024,liu2026riscq}. Micro Blossom implements exact MWPM with parallel graph hardware and a processor for complex matching events~\cite{wu2025}. The two comparisons use different quantum circuits and timers, which Table~\ref{tab:comparison-conditions} lists side by side. We report speed as the ratio of mean latencies, and accuracy as the relative change in \(P_{\rm L}\).

\begin{table}[!htb]
\centering
\small
\setlength{\tabcolsep}{3pt}
\renewcommand{\arraystretch}{1.14}
\caption{\textbf{Conditions of the two decoder comparisons at \(p=0.001\).} Details are given in Supplementary Section~\ref{si-sec:decoder-comparison}.}
\label{tab:comparison-conditions}
\smallskip
\begin{tabular*}{\linewidth}{@{\extracolsep{\fill}}p{.16\linewidth}>{\raggedright\arraybackslash}p{.37\linewidth}>{\raggedright\arraybackslash}p{.41\linewidth}@{}}
\toprule
& SpinalHelios & Micro Blossom\\
\midrule
Hardware & Both on the same VU13P FPGA & Micro Blossom on a VMK180; hybrid on the VU13P design\\
Latency data & Both measured on the board & Micro Blossom: published measurements~\cite{microblossom2025artifact}; hybrid: cycle-accurate RTL simulation at the deployed clocks\\
Quantum circuit & \(Z\)-memory circuit from Supplementary Section~\ref{si-sec:circuits} & Micro Blossom gate schedule and circuit-level noise model; hybrid \(d\) noisy rounds, Micro Blossom \(d-1\)\\
Graph & SpinalHelios: equal edge weights, \(Z\) checks only & Weighted graphs for both\\
Timer & SpinalHelios: last detector layer to first correction; hybrid: full record to logical bit & Micro Blossom: last layer available to result, including processor--accelerator communication\\
Accuracy & Measured outputs of both decoders & Hybrid compared with \pym{}; the archive contains timing only\\
\bottomrule
\end{tabular*}
\end{table}

\begin{figure}[!htb]
\centering
\includegraphics[width=\linewidth]{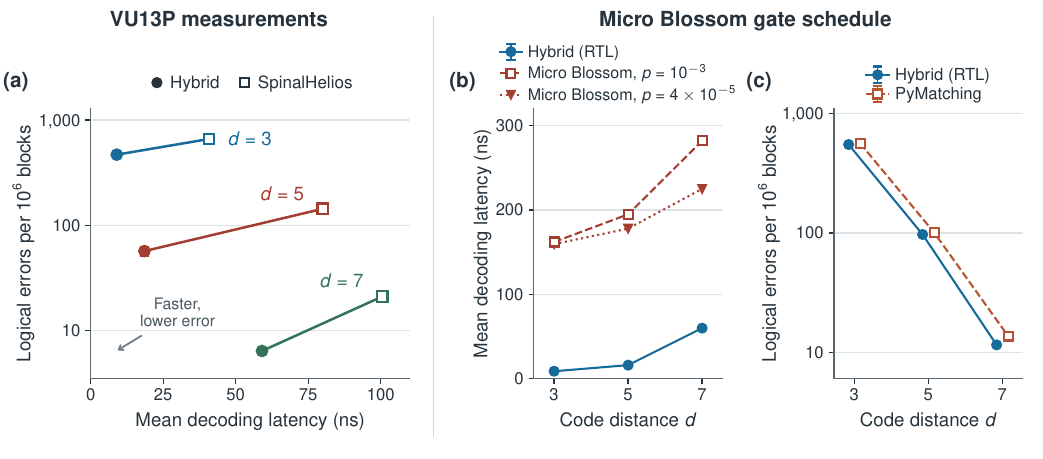}
\caption{\textbf{Comparison with FPGA decoders at \(p=0.001\).}
\textbf{(a)} Board measurements of the hybrid decoder (filled circles) and SpinalHelios (open squares) on the same VU13P FPGA using records from the same \(Z\)-memory circuit at each distance. Each segment connects the two decoders at one distance. The hybrid lies below and to the left of SpinalHelios at every distance. Hybrid \(P_{\rm L}\) at \(d=3,5\) pools ten weighted batches.
\textbf{(b)} Published Micro Blossom streaming latencies on a VMK180 at \(p=10^{-3}\) and at its lowest archived noise strength, \(p=4\times10^{-5}\), together with RTL estimates of the hybrid latency on the Micro Blossom gate schedule. The hybrid processes one additional noisy round.
\textbf{(c)} Logical error probability for the adapted hybrid and floating-point \pym{} on identical weighted records from \(Z\)-memory circuits with the Micro Blossom gate schedule and circuit-level noise model. Points are offset horizontally for visibility. Bars show 95\% sampling intervals where available and can be smaller than the markers.}
\label{fig:decoder-comparison}
\end{figure}

When tested on the same FPGA with records from the same \(Z\)-memory circuit, the hybrid decoder achieved a lower mean latency and a lower logical error probability than SpinalHelios at all three distances (Fig.~\ref{fig:decoder-comparison}(a)). Its mean latency was 4.5\(\times\), 4.3\(\times\), and 1.7\(\times\) lower at \(d=3,5,7\), and its \(P_{\rm L}\) was 29\%, 60\%, and 70\% lower (Supplementary Table~\ref{si-tab:helios-board}). At \(d=7\), the two designs ran at almost the same clock frequency (184.6 and 183.6\,MHz), so the speed difference comes from the number of cycles: 10.9 on average for the hybrid decoder and 18.5 for SpinalHelios. The difference is largest at small distances, where most blocks are empty or nearly empty. SpinalHelios needs 13.7 cycles on average at \(d=3\), whereas the hybrid returns an empty local graph in two cycles and a direct match in a few more. Several algorithmic differences may contribute to the observed accuracy gap. SpinalHelios grows unweighted clusters on the \(Z\) checks alone. The hybrid matches on weighted edges, and its network also uses the \(X\)-check history on the hard blocks.

For the comparison with Micro Blossom, we adapted the hybrid decoder to the gate schedule and circuit-level noise model of the published benchmark~\cite{wu2025,microblossom2025artifact}. We rebuilt the local graphs, retrained the networks, and estimated the hybrid latency by register-transfer-level (RTL) simulation at the deployed clock frequencies. The published Micro Blossom streaming latency was 18\(\times\), 12\(\times\), and 4.7\(\times\) higher than the hybrid estimate at \(d=3,5,7\) (Fig.~\ref{fig:decoder-comparison}(b) and Supplementary Table~\ref{si-tab:micro-blossom-comparison}).

At the lowest archived noise strength, \(p\simeq4\times10^{-5}\), the mean streaming latencies of Micro Blossom were 160, 178, and 225\,ns at \(d=3,5,7\). These values are 98\%, 91\%, and 80\% of the respective means at \(p=10^{-3}\), suggesting a substantial latency floor at low noise. The Micro Blossom timer includes communication between the processor and the accelerator~\cite{wu2025}. The increase in latency at higher noise is consistent with more frequent complex matching events. The hybrid decoder resolves simple blocks entirely in FPGA logic and uses a fixed neural inference schedule for unresolved blocks.

Because the Micro Blossom archive contains timing only, we compared the adapted hybrid with \pym{} on identical records (Fig.~\ref{fig:decoder-comparison}(c)). Its \(P_{\rm L}\) was 2.5\%, 3.8\%, and 15.7\% lower than that of \pym{} at \(d=3,5,7\). One possible reason is that the network sees the \(X\)-check history, which a \(Z\)-only matching graph does not use. We did not test this explanation separately.

\section{Discussion}
\label{sec:disc}

A restricted local matcher contributes to decoding in two ways. It resolves most low-noise blocks in tens of nanoseconds. When it stops, its partial solution serves as a preprocessed input that allows a compact network to decode the remaining blocks accurately. These blocks hold most of the logical errors of the hybrid decoder and of MWPM, so the network's accuracy on them largely determines the accuracy of the whole decoder.

Restricting the matcher also simplifies the hardware. Without blossom contraction and expansion, LSM needs no processor and little control state. It closes timing at 256, 240, and 184.6\,MHz for \(d=3,5,7\), and at \(d=7\) it uses 75,909 lookup tables (9.86\% of the routed design), 17,087 flip-flops, and no DSP blocks (Supplementary Section~\ref{si-sec:fpga-implementation}). At \(d=7\), the neural network accounts for most of the resources used by the hybrid decoder and completes inference in 1.43\,\(\mu\)s. It uses all 6,144 DSP blocks allocated to the design, half of the 12,288 available on the VU13P. At low noise the network is needed for only 1--2\% of blocks. A processor with many logical qubits could therefore pair a lightweight matcher for each logical qubit with a shared network, although this arrangement remains to be tested.

Complex syndromes can require more local matching cycles or trigger neural fallback. The local cycle budget and fixed neural inference schedule together bound the decoding latency of each block. The longest latency observed at \(d=7\) was 1.86\,\(\mu\)s at \(p=0.001\) and 2.55\,\(\mu\)s at \(p=0.010\). Even at \(p=0.001\), the 99th-percentile latency at \(d=7\) was 1.57\,\(\mu\)s, within the neural branch. A controller with a strict deadline must budget for this branch, and the network latency is the main target for further improvement.

Our measurements cover prepared, finite memory blocks with one logical observable. A feedback experiment must also form the detectors and dispatch the conditional operations. Continuous operation further requires overlapping decoding windows and a decoder that accepts blocks at the rate they are produced. Extending the design beyond \(d=7\) will require balancing broader local matching against larger networks, on-chip weight storage, and routing between FPGA regions.

The approach of passing intermediate decoder state to a compact network is not limited to LSM. Cluster boundaries from Union--Find or clustering decoders~\cite{delfosse2021,ziad2025,barber2025collision} and reliability estimates from belief propagation before ordered-statistics decoding (BP--OSD)~\cite{roffe2020} could serve as similar inputs. Quantum low-density parity-check codes are a natural test case. Their post-processing is computationally demanding, and several logical observables share one syndrome record.

\section{Methods}
\label{sec:methods}
\subsection{Local sparse matching}
\label{sec:local-sparse-matching}

LSM starts with one search tree per unmatched defect. Each tree initially consists of a single vertex, the unmatched root. At \(d=7\), a tree can also contain matched pairs, so that paths from the root alternate between unmatched and matched edges. Vertices at even depth, including the root, are \emph{outer}, and vertices at odd depth are \emph{inner}. Each detector vertex has an integer radius \(r_u\) in graph-cost units, initially zero. The growth rate \(\sigma_u\) is \(+1\) for outer vertices, \(-1\) for inner vertices, and zero otherwise. Matched defects outside a tree keep their radii fixed. Inactive vertices and the boundary have zero radius and do not grow. For an edge \(e=(u,v)\) of cost \(w_e\), the slack \(g_e\) is the remaining cost before contact. The growth front \(E_{\rm front}\) consists of the edges with at least one outer endpoint and no inner endpoint. The next contact occurs after the smallest growth increment on this front,
\begin{equation}
 g_e=w_e-r_u-r_v,\qquad
 \Delta_e=\frac{g_e}{\sigma_u+\sigma_v},\qquad
 \Delta=\min_{e\in E_{\rm front}}\Delta_e .
 \label{eq:growth-gap}
\end{equation}
Once the arithmetic checks pass, every radius changes by \(\sigma_u\Delta\), and the front edges that attain the minimum become \emph{tight}.

\begin{figure}[!htb]
\centering
\includegraphics[max width=\linewidth]{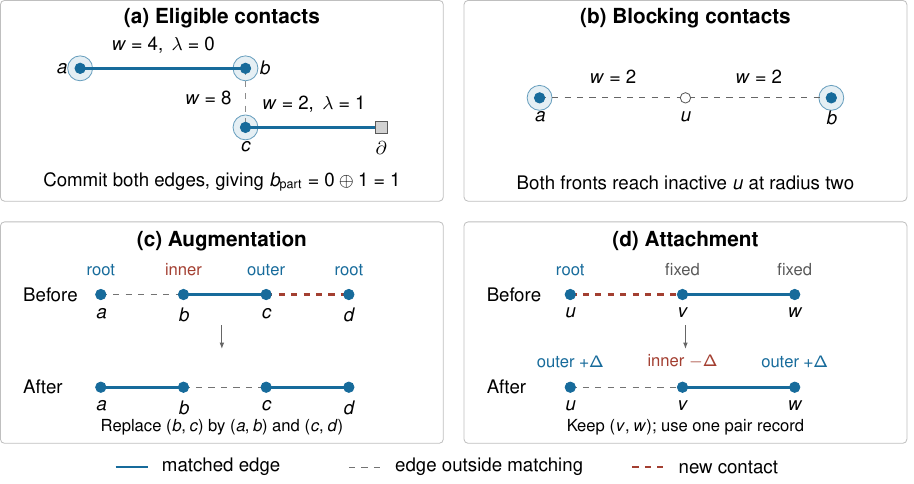}
\caption{\textbf{Local matching operations.} Filled circles denote defects, the open circle an inactive vertex, and the square the boundary. Blue edges are matched, and red dashed edges indicate new contacts.
\textbf{(a)} At radius two, the pair and the boundary match are committed together.
\textbf{(b)} The two defects reach the same inactive vertex but have no direct edge between them.
\textbf{(c)} Augmentation replaces one match with two along an alternating path.
\textbf{(d)} Attachment extends the search tree while keeping its matched pair. Signs indicate the next radius changes. Only the \(d=7\) design supports \textbf{(c,d)}.}
\label{fig:growth}
\end{figure}

An inactive vertex can limit growth even though it carries no defect. An edge from an outer vertex to an inactive vertex lies on the growth front and can set \(\Delta\). LSM cannot match the two endpoints or grow a region through the inactive vertex. In Fig.~\ref{fig:growth}(b), defects \(a\) and \(b\) both reach the inactive vertex \(u\), and pairing them along the two-edge path \(a\)--\(u\)--\(b\) would require growth through \(u\). Sparse Blossom handles this case by tracking regions that cover several vertices~\cite{higgott2025}. LSM omits this tracking, so the edge logic can compute the slack from the fixed edge cost and the two endpoint radii alone. If no other edge at the same contact allows an update, the block is rejected.

At each contact, LSM tests the following rules in order and applies the first one whose conditions are met. The lowest edge index breaks ties.
\begin{enumerate}
\item \emph{Direct matching (all distances).} Each unmatched root without attached pairs proposes its earliest eligible edge to another such root or to the boundary. Two roots are paired if they propose the same edge to each other, and a root is matched to the boundary if it proposes the boundary edge. All winning edges at this contact are committed in the same clock cycle. In Fig.~\ref{fig:growth}(a), the two defects on the edge of cost four each grow by two while the third defect reaches the boundary at cost two, and both edges are committed together.
\item \emph{Augmentation (\(d=7\) only).} A tight contact can match an unresolved root by revising earlier pairings. In Fig.~\ref{fig:growth}(c), the tree rooted at \(a\) contains the pair \((b,c)\), and the contact between \(c\) and the unmatched root \(d\) replaces \((b,c)\) with \((a,b)\) and \((c,d)\). In general, augmentation reverses the matched status of every edge on an alternating path \(P\),
\begin{equation}
 C_{\rm part}\leftarrow C_{\rm part}\mathbin{\triangle}P,\qquad
 b_{\rm part}\leftarrow b_{\rm part}\oplus\bigoplus_{e\in P}\lambda_e ,
 \label{eq:local-augmentation}
\end{equation}
where \(\triangle\) is the symmetric difference of edge sets.
\item \emph{Attachment (\(d=7\) only).} When an outer vertex \(u\) touches a matched defect \(v\) whose partner \(w\) is not the boundary, LSM keeps \((v,w)\) and adds both vertices to the tree, \(v\) as inner and \(w\) as outer, so that growth can continue from \(w\) (Fig.~\ref{fig:growth}(d)). Four records shared by all trees store attached pairs, so at most four pairs can be attached at once.
\item \emph{Rejection.} If none of these rules applies, LSM stops and hands the block to the network. At \(d=3,5\), this includes every case that would require changing a committed pair.
\end{enumerate}

LSM accepts a block when no unmatched defect remains (at \(d=7\), no outer vertex) and the final arithmetic checks pass. It rejects the block if no update is possible at a contact, if an arithmetic or growth check fails, or if the cycle budget expires. For example, the growth check fails if the next increment would make an inner radius negative. The budget is 32 clock cycles at \(d=3,5\) and 256 at \(d=7\), including the terminal cycle. On rejection, the hardware freezes the matching registers and keeps the full detector record. Supplementary Section~\ref{si-sec:local-termination-handoff} gives the complete rule set as an algorithm, the order in which the stopping conditions are checked, and the timing of state capture.

\subsection{Neural inference using the matching state}
\label{sec:neural-inference}

Each network receives the full detector record \(s\), including the \(X\)-check detectors outside \(G_{\rm loc}\), together with an encoding \(z\) of the frozen matching state. The encoding includes \(b_{\rm part}\), the unresolved defects, and the progress of the search. At \(d=3,5\), fully connected layers process these inputs directly. At \(d=7\), a \(3\times3\) convolution first combines the features of neighboring stabilizers, and its output is concatenated with a path that carries every detector bit past the convolution. Supplementary Section~\ref{si-sec:fpga-networks} and Supplementary Fig.~\ref{si-fig:networks} give the architectures, feature definitions, and integer encodings.

The networks were trained on locally rejected blocks at \(p=0.010\) to predict \(r=b\oplus b_{\rm part}\), using quantization-aware training with 8-bit weights and activations. At inference, the hardware compares an integer score \(g_d(s,z)\) with a threshold \(\tau_d\) calibrated on held-out data and sets \(\hat r=1\) when \(g_d(s,z)\geq\tau_d\). The decoder output is
\begin{equation}
\hat b=
\begin{cases}
 b_{\rm part}, & \text{local acceptance},\\
 b_{\rm part}\oplus\hat r, & \text{local rejection}.
\end{cases}
\label{eq:decision}
\end{equation}

\section*{Data availability}
\begingroup
\raggedright
The data supporting the findings of this study, including the simulated detector records, FPGA measurements, software decoder predictions, and source data for all figures and tables, are available on Zenodo at \mbox{\url{https://doi.org/10.5281/zenodo.25446292}}.
\endgroup

\section*{Code availability}
\begingroup
\raggedright
The source code for the hybrid decoder, including the Vivado and Vitis projects, trained neural network weights, and scripts for training, data acquisition, and analysis, is available on Zenodo at \mbox{\url{https://doi.org/10.5281/zenodo.25446292}}.

\endgroup

\section*{Acknowledgments}
We thank Yingfei Gu, Mingxin He and Chao Xu for insightful discussions on benchmarking our hybrid decoder against other surface-code decoders.

\section*{Author contributions}
Z.L. conceived the hybrid decoding scheme and performed the experiments. Z.L., Y.W.~(Wang), A.D., Y.W.~(Wu), W.Z., and W.C. participated in discussions and interpretation of the results. Z.L., Y.W.~(Wang), W.Z., and W.C. contributed to writing the manuscript.

\section*{Competing interests}
W.Z. is Chief Technology Officer, W.C. and W.Z. are share-holders, of Qosmos Technology Co. Ltd. The other authors declare no competing interests.

\section*{AI use declaration}
The authors used Codex (OpenAI) and Claude (Anthropic) to assist with language polishing and manuscript revision. For the figures, the data were pre-existing; Codex and Claude assisted in coding figures from data. The authors reviewed and verified all AI-assisted content and take full responsibility for the final manuscript.

\bibliographystyle{unsrtnat}
\bibliography{references}

@article{dennis2002,
  author = {Dennis, Eric and Kitaev, Alexei and Landahl, Andrew and Preskill, John},
  title = {Topological quantum memory},
  journal = {J. Math. Phys.},
  volume = {43},
  pages = {4452--4505},
  year = {2002},
  doi = {10.1063/1.1499754}
}

@article{fowler2012,
  author = {Fowler, Austin G. and Mariantoni, Matteo and Martinis, John M. and Cleland, Andrew N.},
  title = {Surface codes: Towards practical large-scale quantum computation},
  journal = {Phys. Rev. A},
  volume = {86},
  pages = {032324},
  year = {2012},
  doi = {10.1103/PhysRevA.86.032324}
}

@article{skoric2023,
  author = {Skoric, Luka and Browne, Dan E. and Barnes, Kenton M. and Gillespie, Neil I. and Campbell, Earl T.},
  title = {Parallel window decoding enables scalable fault tolerant quantum computation},
  journal = {Nat. Commun.},
  volume = {14},
  pages = {7040},
  year = {2023},
  doi = {10.1038/s41467-023-42482-1}
}

@article{bluvstein2024,
  author = {Bluvstein, Dolev and others},
  title = {Logical quantum processor based on reconfigurable atom arrays},
  journal = {Nature},
  volume = {626},
  pages = {58--65},
  year = {2024},
  doi = {10.1038/s41586-023-06927-3}
}

@article{bluvstein2026,
  author = {Bluvstein, Dolev and others},
  title = {A fault-tolerant neutral-atom architecture for universal quantum computation},
  journal = {Nature},
  volume = {649},
  pages = {39--46},
  year = {2026},
  doi = {10.1038/s41586-025-09848-5}
}

@article{ryananderson2021,
  author = {Ryan-Anderson, C. and others},
  title = {Realization of real-time fault-tolerant quantum error correction},
  journal = {Phys. Rev. X},
  volume = {11},
  pages = {041058},
  year = {2021},
  doi = {10.1103/PhysRevX.11.041058}
}

@misc{lavasani2026,
  author = {Lavasani, Ali and others},
  title = {Quantum error correction well below the color code threshold},
  year = {2026},
  url = {https://arxiv.org/abs/2610.24077}
}

@article{google2025,
  author = {{Google Quantum AI and Collaborators}},
  title = {Quantum error correction below the surface code threshold},
  journal = {Nature},
  volume = {638},
  pages = {920--926},
  year = {2025},
  doi = {10.1038/s41586-024-08449-y}
}

@article{caune2026,
  author = {Caune, Laura and others},
  title = {Demonstrating real-time and low-latency quantum error correction with superconducting qubits},
  journal = {Nat. Commun.},
  volume = {17},
  pages = {7383},
  year = {2026},
  doi = {10.1038/s41467-026-73331-6}
}

@article{higgott2025,
  author = {Higgott, Oscar and Gidney, Craig},
  title = {Sparse blossom: correcting a million errors per core second with minimum-weight matching},
  journal = {Quantum},
  volume = {9},
  pages = {1600},
  year = {2025},
  doi = {10.22331/q-2025-01-20-1600}
}

@article{pymatching,
  author = {Higgott, Oscar},
  title = {{PyMatching}: A {Python} Package for Decoding Quantum Codes with Minimum-Weight Perfect Matching},
  journal = {ACM Trans. Quantum Comput.},
  volume = {3},
  pages = {1--16},
  year = {2022},
  doi = {10.1145/3505637}
}

@inproceedings{wu2023fusion,
  author = {Wu, Yue and Zhong, Lin},
  title = {{Fusion Blossom}: Fast {MWPM} Decoders for {QEC}},
  booktitle = {2023 IEEE International Conference on Quantum Computing and Engineering (QCE)},
  volume = {1},
  pages = {928--938},
  year = {2023},
  publisher = {IEEE},
  doi = {10.1109/QCE57702.2023.00107}
}

@inproceedings{wu2025,
  author = {Wu, Yue and Liyanage, Namitha and Zhong, Lin},
  title = {{Micro Blossom}: Accelerated Minimum-Weight Perfect Matching Decoding for Quantum Error Correction},
  booktitle = {Proceedings of the 30th ACM International Conference on Architectural Support for Programming Languages and Operating Systems},
  volume = {2},
  pages = {639--654},
  year = {2025},
  publisher = {ACM},
  doi = {10.1145/3676641.3716005}
}

@misc{zhang2023,
  author = {Zhang, Mengyu and others},
  title = {A Scalable, Fast and Programmable Neural Decoder for Fault-Tolerant Quantum Computation Using Surface Codes},
  eprint = {2305.15767},
  url = {https://arxiv.org/abs/2305.15767},
  archivePrefix = {arXiv},
  primaryClass = {quant-ph},
  year = {2023}
}

@article{overwater2022,
  author = {Overwater, Ramon W. J. and Babaie, Masoud and Sebastiano, Fabio},
  title = {Neural-Network Decoders for Quantum Error Correction Using Surface Codes: A Space Exploration of the Hardware Cost-Performance Tradeoffs},
  journal = {IEEE Trans. Quantum Eng.},
  volume = {3},
  pages = {3101719},
  year = {2022},
  doi = {10.1109/TQE.2022.3174017}
}

@article{baireuther2018,
  author = {Baireuther, Paul and O'Brien, Thomas E. and Tarasinski, Brian and Beenakker, Carlo W. J.},
  title = {Machine-learning-assisted correction of correlated qubit errors in a topological code},
  journal = {Quantum},
  volume = {2},
  pages = {48},
  year = {2018},
  doi = {10.22331/q-2018-01-29-48}
}

@article{liyanage2024,
  author = {Liyanage, Namitha and Wu, Yue and Tagare, Siona and Zhong, Lin},
  title = {{FPGA}-based Distributed Union--Find Decoder for Surface Codes},
  journal = {IEEE Trans. Quantum Eng.},
  volume = {5},
  pages = {3103318},
  doi = {10.1109/TQE.2024.3467271},
  year = {2024}
}

@article{delfosse2021,
  author = {Delfosse, Nicolas and Nickerson, Naomi H.},
  title = {Almost-linear time decoding algorithm for topological codes},
  journal = {Quantum},
  volume = {5},
  pages = {595},
  year = {2021},
  doi = {10.22331/q-2021-12-02-595}
}

@article{roffe2020,
  author = {Roffe, Joschka and White, David R. and Burton, Simon and Campbell, Earl},
  title = {Decoding across the quantum low-density parity-check code landscape},
  journal = {Phys. Rev. Research},
  volume = {2},
  pages = {043423},
  year = {2020},
  doi = {10.1103/PhysRevResearch.2.043423}
}

@article{ziad2025,
  author = {Ziad, Abbas B. and others},
  title = {Local clustering decoder as a fast and adaptive hardware decoder for the surface code},
  journal = {Nat. Commun.},
  volume = {16},
  pages = {11048},
  year = {2025},
  doi = {10.1038/s41467-025-66773-x}
}

@misc{yang2026,
  author = {Yang, Xiaohan and others},
  title = {Real-time Surface-Code Error Correction Using an {FPGA}-based Neural-Network Decoder},
  eprint = {2605.04892},
  url = {https://arxiv.org/abs/2605.04892},
  archivePrefix = {arXiv},
  primaryClass = {quant-ph},
  year = {2026}
}

@article{chamberland2023,
  author = {Chamberland, Christopher and Goncalves, Luis and Sivarajah, Prasahnt and Peterson, Eric and Grimberg, Sebastian},
  title = {Techniques for combining fast local decoders with global decoders under circuit-level noise},
  journal = {Quantum Sci. Technol.},
  volume = {8},
  pages = {045011},
  year = {2023},
  doi = {10.1088/2058-9565/ace64d}
}

@article{varsamopoulos2020,
  author = {Varsamopoulos, Savvas and Bertels, Koen and Almudever, Carmen G.},
  title = {Comparing Neural Network Based Decoders for the Surface Code},
  journal = {IEEE Trans. Comput.},
  volume = {69},
  pages = {300--311},
  year = {2020},
  doi = {10.1109/TC.2019.2948612}
}

@inproceedings{ravi2023clique,
  author = {Ravi, Gokul Subramanian and others},
  title = {Better Than Worst-Case Decoding for Quantum Error Correction},
  booktitle = {Proceedings of the 28th ACM International Conference on Architectural Support for Programming Languages and Operating Systems},
  volume = {2},
  pages = {88--102},
  year = {2023},
  publisher = {ACM},
  doi = {10.1145/3575693.3575733}
}

@inproceedings{alavisamani2024,
  author = {Alavisamani, Narges and Vittal, Suhas and Ayanzadeh, Ramin and Das, Poulami and Qureshi, Moinuddin},
  title = {Promatch: Extending the Reach of Real-Time Quantum Error Correction with Adaptive Predecoding},
  booktitle = {Proceedings of the 29th ACM International Conference on Architectural Support for Programming Languages and Operating Systems},
  volume = {3},
  pages = {818--833},
  year = {2024},
  publisher = {ACM},
  doi = {10.1145/3620666.3651339}
}

@article{gidney2021,
  author = {Gidney, Craig},
  title = {Stim: a fast stabilizer circuit simulator},
  journal = {Quantum},
  volume = {5},
  pages = {497},
  year = {2021},
  doi = {10.22331/q-2021-07-06-497}
}

@article{wilson1927,
  author = {Wilson, Edwin B.},
  title = {Probable Inference, the Law of Succession, and Statistical Inference},
  journal = {J. Am. Stat. Assoc.},
  volume = {22},
  pages = {209--212},
  year = {1927},
  doi = {10.1080/01621459.1927.10502953}
}

@misc{delfosse2020,
  author = {Delfosse, Nicolas},
  title = {Hierarchical decoding to reduce hardware requirements for quantum computing},
  year = {2020},
  url = {https://arxiv.org/abs/2001.11427}
}

@misc{toshio2025,
  author = {Toshio, Riki and others},
  title = {Decoder Switching: Breaking the Speed-Accuracy Tradeoff in Real-Time Quantum Error Correction},
  year = {2025},
  url = {https://arxiv.org/abs/2510.25222}
}

@misc{caune2023partial,
  author = {Caune, Laura and Reid, Brendan and Camps, Joan and Campbell, Earl},
  title = {Belief propagation as a partial decoder},
  year = {2023},
  url = {https://arxiv.org/abs/2306.17142}
}

@inproceedings{shor1996,
  author = {Shor, Peter W.},
  title = {Fault-tolerant quantum computation},
  booktitle = {Proceedings of the 37th Annual Symposium on Foundations of Computer Science},
  pages = {56--65},
  year = {1996},
  publisher = {IEEE},
  doi = {10.1109/SFCS.1996.548464}
}

@article{shor1995,
  author = {Shor, Peter W.},
  title = {Scheme for reducing decoherence in quantum computer memory},
  journal = {Phys. Rev. A},
  volume = {52},
  pages = {R2493--R2496},
  year = {1995},
  doi = {10.1103/PhysRevA.52.R2493}
}

@misc{liu2026riscq,
  author = {Liu, Junyi and Lee, Yi and Xu, Yilun and Huang, Gang and Wu, Xiaodi},
  title = {A Scalable Open-Source {QEC} System with Sub-Microsecond Decoding-Feedback Latency},
  year = {2026},
  eprint = {2603.16203},
  archivePrefix = {arXiv},
  primaryClass = {quant-ph},
  url = {https://arxiv.org/abs/2603.16203}
}

@article{bausch2024alphaqubit,
  author = {Bausch, Johannes and others},
  title = {Learning high-accuracy error decoding for quantum processors},
  journal = {Nature},
  volume = {635},
  pages = {834--840},
  year = {2024},
  doi = {10.1038/s41586-024-08148-8}
}

@article{barber2025collision,
  author = {Barber, Ben and others},
  title = {A real-time, scalable, fast and resource-efficient decoder for a quantum computer},
  journal = {Nat. Electron.},
  volume = {8},
  pages = {84--91},
  year = {2025},
  doi = {10.1038/s41928-024-01319-5}
}

@misc{microblossom2025artifact,
  author       = {Wu, Yue},
  title        = {Artifact Evaluation for {Micro Blossom}:
                  Accelerated Minimum-Weight Perfect Matching
                  Decoding for Quantum Error Correction},
  year         = {2025},
  howpublished = {Zenodo, version \texttt{ae}},
  doi          = {10.5281/zenodo.14773458},
  note         = {\doi{10.5281/zenodo.14773458}}
}

@article{smith2023predecoder,
  author = {Smith, Samuel C. and Brown, Benjamin J. and Bartlett, Stephen D.},
  title = {Local Predecoder to Reduce the Bandwidth and Latency of Quantum Error Correction},
  journal = {Phys. Rev. Applied},
  volume = {19},
  pages = {034050},
  year = {2023},
  doi = {10.1103/PhysRevApplied.19.034050}
}

@article{varsamopoulos2018feedforward,
  author = {Varsamopoulos, Savvas and Criger, Ben and Bertels, Koen},
  title = {Decoding small surface codes with feedforward neural networks},
  journal = {Quantum Sci. Technol.},
  volume = {3},
  pages = {015004},
  year = {2018},
  doi = {10.1088/2058-9565/aa955a}
}

\end{document}


\maketitle

\section{Local matching rules and state capture}
\label{sec:local-termination-handoff}

This section collects the complete behavior of local sparse matching (LSM) in one place. Main-text Methods gives the same rules in shorter form. LSM alternates between two steps. It first finds the next contact on the growth front, and it then tries to update the matching at that contact. Algorithm~1 lists the steps executed for one block. The rules for each update follow it.

\medskip
\noindent\fbox{\begin{minipage}{\dimexpr\linewidth-2\fboxsep-2\fboxrule}
\small
\textbf{Algorithm 1.} LSM for one block (busy-cycle counter \(c\), budget \(B=32\) at \(d=3,5\) and \(256\) at \(d=7\))
\begin{enumerate}
\setlength{\itemsep}{1pt}
\item Set every vertex \(u\) with \(s_u=1\) as a singleton unmatched root with radius zero. Set \(C_{\rm part}=\varnothing\) and \(b_{\rm part}=0\). If there is no defect, accept.
\item \label{alg:loop} If \(c\geq B-1\), reject with code 3. This test precedes every other action in every cycle.
\item If no unmatched defect remains (at \(d=7\), no outer vertex) and the output checks pass, accept with code 0 and return \(b_{\rm part}\).
\item Compute the slack and increment of every front edge (main-text Equation~\eqref{art-eq:growth-gap}) and the minimum \(\Delta\). Edges to inactive or fixed matched vertices are included. If the front is invalid, reject with code 2. If an inner radius would become negative or the growth time would overflow (\(d=7\)), reject with code 1.
\item Advance every radius by \(\sigma_u\Delta\). The front edges that attain \(\Delta\) are now tight.
\item Apply the first applicable update, in this order: (i) direct matching, (ii) augmentation (\(d=7\)), (iii) attachment (\(d=7\)). Within (ii) and (iii), the lowest edge index wins.
\item If no update applies, reject with code 1. Otherwise return to step~\ref{alg:loop}.
\end{enumerate}
\end{minipage}}
\medskip

An inactive vertex (\(s_u=0\)) remains in \(G_{\rm loc}\) and can stop local growth. An edge from an outer vertex to this inactive vertex can determine \(\Delta\), but it cannot enter the matching because its inactive endpoint carries no defect. Full sparse-blossom matching would let a region continue beyond such a vertex and represent the region as covering several vertices~\cite{higgott2025}. LSM does not do this. Its radius state is attached to defects only. At \(d=3,5\), unmatched defects share one growth-time register, and at \(d=7\) each vertex stores its own radius. On the FPGA, the edge logic compares the sum of the endpoint radii with the edge cost. All edges can therefore be tested independently using identical logic, which simplifies control. As a consequence, two defects separated by an inactive vertex, as in main-text Figure~\ref{art-fig:growth}(b), can be paired only through a direct edge. If none exists, the block is rejected unless another edge at the same contact permits an update.

For direct matching, LSM considers the set \(U\) of unmatched roots with no attached pair. For \(u\in U\), let \(\pi(u)\) denote the earliest incident edge joining \(u\) to a different member of \(U\) or to the boundary \(\partial\). The lowest edge index resolves equal contact times. If no edge is eligible, set \(\pi(u)=\varnothing\). The edges committed at this contact form the set
\begin{equation}
\begin{aligned}
W={}&\{(u,v)\in E:u,v\in U,\ \pi(u)=\pi(v)=(u,v),\ \Delta_{uv}=\Delta\}\\
 &{}\cup \{(u,\partial)\in E:u\in U,\ \pi(u)=(u,\partial),\ \Delta_{u\partial}=\Delta\}.
\end{aligned}
\label{eq:direct-winners}
\end{equation}
If \(W\) is nonempty, LSM commits all its edges in parallel and fixes the radii of their detector endpoints. These edges are disjoint on detector vertices, and several may end at the boundary. At \(d=3,5\), all roots remain singletons and a committed match is never reopened. Any contact that could only be resolved by changing a committed pair therefore leads to rejection.

At \(d=7\), LSM can update a search tree when \(W\) is empty. It tries augmentation before attachment and performs at most one tree update per contact. Augmentation is possible when a tight edge connects outer vertices of different trees, an outer vertex and the boundary, or an outer vertex and a fixed defect matched to the boundary. The path consists of the paths to the relevant roots and the contact edge, and in the third case also the old boundary edge. The controller follows the parent links, reverses the matched status along the path, and releases the storage records of the affected trees. An outer--outer contact within a single tree would require blossom contraction, which LSM does not support, so it cannot start an augmentation.

Attachment requires an outer vertex \(u\), a fixed defect \(v\) joined to it by a tight edge, and a partner \(w\) of \(v\) that is not the boundary. The new parent link is \(u\)--\(v\), and \(v\)--\(w\) stays matched. A record holds the inner vertex \(v\), the outer vertex \(w\), the tree root, the parent outer vertex \(u\), and the connecting edge. The four records are shared by all trees. When all four are occupied, an existing tree can still be augmented, but no new pair can be attached.

When several stopping conditions in Algorithm~1 hold in the same cycle, the first applicable row in the table below determines the outcome. The busy-cycle count \(c\) starts at zero and is tested before each clock edge. The first row takes priority over the action of every phase, including a phase that would signal completion. The remaining rows are checked in the phases indicated. A dash denotes continued execution.

\medskip
\noindent\begin{minipage}{\linewidth}
\small
\setlength{\tabcolsep}{3pt}
\begin{tabular*}{\linewidth}{@{\extracolsep{\fill}}p{.205\linewidth}p{.435\linewidth}p{.23\linewidth}c@{}}
\toprule
Phase & Condition & Action & Code\\
\midrule
Every busy clock & \(c\geq B-1\) & Stop at budget & 3\\
Completion & All local defects resolved and final checks passed & Return \(b_{\rm part}\) & 0\\
Search or output & Invalid growth front or accumulator overflow & Flag invalid state & 2\\
Before growth & Inner radius would become negative or growth time would overflow (\(d=7\)) & Stop before growth & 1\\
At contact & No supported matching update & Stop at contact & 1\\
Otherwise & Current phase can proceed & Continue & --\\
\bottomrule
\end{tabular*}
\end{minipage}
\medskip

The weight accumulator uses fixed-width registers to sum the costs \(w_e\) of matched edges. At \(d=3,5\), completion requires that no defect remain unmatched and that the accumulator pass its overflow check. At \(d=7\) no outer vertex may remain, and a nonempty local record must pass the final accumulator check. The matcher maintains logical parity through its updates and does not test global minimum weight at acceptance.

The growth checks detect negative slack, zero or odd edge costs, nonintegral contact increments between two outer vertices, and the absence of a representable next contact. At \(d=7\), an inner vertex may shrink to radius zero when \(\Delta=r_u\). A larger increment would make its radius negative and triggers code 1 before the update. LSM does not expand a blossom at zero radius.

The local cycle budget \(B\) includes the cycle in which LSM stops. One round of direct matching takes three clock cycles at \(d=3,5\) and four at \(d=7\). Tree bookkeeping, path traversal, and output checks use the same budget. The measured decoding latency also includes handoff and result publication.

At \(d=3\), only code 1 with a local count at most 32 and a growth time at most 15 is admitted to the network. Other rejections signal a hardware error. At \(d=5,7\), every rejection is forwarded, with an additional error flag for codes 2 and 3 at \(d=7\). Neither code 2 nor code 3 occurred in the reported timing or accuracy measurements.

At handoff, the network receives features derived from the local registers \(X_{\rm cap}\) as they stand immediately after the terminal clock edge, including any writes on that edge. Invalid growth is detected before the proposed radius update. An unsupported contact is detected after growth to the contact. If a budget limit interrupts a multicycle operation, the registers are read without rolling back partial updates.

The distance-specific encoding function \(\Phi_d\) maps the detector record \(s\), captured registers, terminal count \(c_{\rm cap}\), and termination code \(\rho\) to the network features \(z=\Phi_d(s,X_{\rm cap},c_{\rm cap},\rho)\). The wrapper also retains \(s\) and \(b_{\rm part}\) for inference and the final logical decision. The residual check bit at vertex \(u\) is
\begin{equation}
\epsilon_u=s_u\oplus\bigoplus_{e\ni u}\mathbf{1}[e\in C_{\rm part}],
\label{eq:local-residual-check}
\end{equation}
where \(\mathbf{1}[A]\) is one if \(A\) holds and zero otherwise. A residual bit of one means the matched edges at \(u\) do not yet reproduce its measured parity. The networks receive different subsets of the registered quantities, as specified in Section~\ref{sec:fpga-networks}. Tree parent links remain internal to the matcher.

\section{Neural networks deployed on the FPGA}
\label{sec:fpga-networks}

\begin{figure}[!htb]
\centering
\includegraphics[max width=\linewidth]{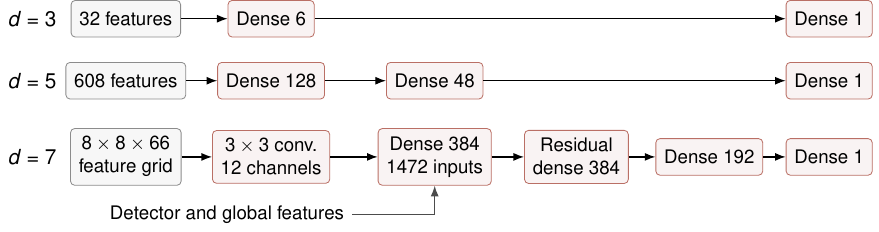}
\caption{\textbf{Neural networks deployed on the FPGA.} The three architectures contain 205, 84,193, and 794,725 weights and biases. Dense layers are labeled by their output widths. At \(d=7\) the first dense layer combines convolutional features with the detector and global inputs that bypass the convolution. Each network produces a scalar score for a residual logical flip.}
\label{fig:networks}
\end{figure}

Figure~\ref{fig:networks} shows the three networks used in the FPGA measurements. Each receives the full detector record \(s\) and a distance-specific encoding \(z\) of the local state at rejection (Section~\ref{sec:local-termination-handoff}). In a dense layer, each output is a weighted sum of the inputs plus a bias. Hidden layers apply the rectified linear unit \(\operatorname{ReLU}(x)=\max(0,x)\), and the final layer produces one signed score.

At \(d=3\), the network takes 24 detector bits and eight matching features as input. Three features give the partial logical parity \(b_{\rm part}\), the accumulated graph growth time, and the elapsed local clock count. Four more give the parity of the unmatched defects across time at each of four spatial check positions. The last feature indicates whether the first vertex in the local detector ordering has been matched. The resulting \(32\to6\to1\) network has 205 weights and biases. While the matcher runs, the FPGA computes the contribution of the 24 detector bits to each hidden unit and includes that unit's bias. On rejection it adds the contribution of the eight matching features, then applies ReLU once to the complete sum.

At \(d=5\), the network receives each of the 120 detector bits together with its cumulative parity. This parity is the exclusive OR (XOR) of all detector bits at the same check position up to and including that time slice. Five features describe each of the 72 retained detector vertices. Two flags indicate whether the vertex carries an unmatched defect and whether it is matched. The remaining features give the growth time stored when a match was committed, the observable label of the matched edge, and the earliest eligible contact time stored for that vertex. The eight global inputs are \(b_{\rm part}\), three flags for rejection codes 1, 2, and 3, the accumulated growth time, the elapsed local clock count, and the constants zero and one. This gives \(120+120+5\times72+8=608\) inputs. The \(608\to128\to48\to1\) network has 84,193 weights and biases. Two regions of the FPGA compute disjoint groups of the 128 first-layer outputs in parallel. The next layer takes all 128 activations as input.

At \(d=7\), seven noisy rounds of stabilizer measurements produce eight detector time slices. The first compares the initial outcomes with the prepared-state constraints, the six intermediate slices compare consecutive rounds, and the last compares the final stabilizer outcomes with the terminal data-qubit readout. The two end slices contain 24 detectors each and each intermediate slice contains 48, giving \(24+6\times48+24=336\). Each slice uses an \(8\times8\) grid of stabilizer coordinates that includes boundary sites and padding. Eight planes contain the detector bits and another eight contain their cumulative parities. Six quantities from the matcher each occupy eight more planes, one per time slice. They are the residual check bit \(\epsilon_u\) from Equation~\eqref{eq:local-residual-check}, the matched flag, the outer and inner tree flags, the radius, and the observable label of the matched edge. Detector planes are zero where no detector is defined, and matching-state planes are zero where no local vertex is present. Two fixed planes complete the 66 input channels. One marks valid stabilizer positions, and the other distinguishes \(X\) checks (one) from \(Z\) checks (zero). Both are zero at padded sites.

A \(3\times3\) convolution with stride one and one cell of zero padding produces 12 channels on the same grid. After ReLU these give \(12\times8\times8=768\) features. A separate path bypasses the convolution and supplies the 336 detector bits, their 336 cumulative parities, and the eight global quantities defined for \(d=5\). Concatenating the 768 convolutional features with these 680 bypass features and 24 fixed zeros gives 1472 inputs to the dense layers. Their widths are \(1472\to384\to384\to192\to1\). The second 384-unit layer has an identity skip connection. For input \(\mathbf h\), weights \(W\), and bias \(\boldsymbol\beta\), it computes \(\operatorname{ReLU}(W\mathbf h+\boldsymbol\beta+\mathbf h)\). The skip and dense contributions are added before activation and quantization. For the final readout, three FPGA regions each form a partial dot product from 64 of the 192 hidden activations. The three sums and one output bias are combined before rescaling. The model has 794,725 weights and biases, including the weights attached to the 24 padded inputs.

We trained all three networks on simulated memory experiments at \(p=0.010\) (Section~\ref{sec:circuits}), retaining \(10^8\), \(10^8\), and \(2\times10^8\) locally rejected records at \(d=3,5,7\), respectively. The target was \(b\oplus b_{\rm part}\), where the simulator supplies the logical flip \(b\). We minimized binary cross-entropy using quantization-aware training, which emulates the fixed-point operations in the forward pass. For each candidate checkpoint, we chose the threshold that maximized accuracy on held-out calibration records. A separate validation set guided checkpoint selection. We fixed the weights and threshold before testing.

The FPGA encodes binary zero and one as 0 and 64, respectively, in the \(d=3,5\) networks and at the convolutional input of the \(d=7\) network. The \(d=7\) bypass encodes the same binary values as 0 and 32 to match the fixed-point scale of the convolutional output. Before quantization, the normalized values of the growth time \(t\) and elapsed local clock count \(c_{\rm cap}\) are \(t/16\) and \(c_{\rm cap}/32\) at \(d=3,5\), and \(t/64\) and \(\lfloor c_{\rm cap}/4\rfloor/64\) at \(d=7\). Each vertex radius at \(d=7\) is scaled by \(1/32\). Each layer uses signed 8-bit weights with a power-of-two scale per output channel. The hardware accumulates products and biases at wider precision, then rescales and clips each hidden activation to an unsigned 8-bit value. The final readout uses a signed 16-bit integer code \(g_d(s,z)\) that represents a logit of \(2^{-8}g_d(s,z)\). In integer units the deployed thresholds are \((\tau_3,\tau_5,\tau_7)=(-7,12,-4)\). A score at or above the threshold sets the predicted residual bit to one. The FPGA takes the XOR of this bit and \(b_{\rm part}\) to obtain the logical prediction in Equation~\eqref{art-eq:decision}.

We measured the additional time for neural inference after local rejection. At \(d=3,5\), the networks required four cycles at 256~MHz (\(15.6\ns\)) and 56 cycles at 240~MHz (\(233\ns\)), respectively. At \(d=7\) the network takes 258 cycles of its own 180~MHz clock (\(1.43\us\)). Including transfers into and out of this clock domain, the measured interval from rejection to the published result is 280 or 281 cycles of the 184.615~MHz local clock (about \(1.52\us\)). Section~\ref{sec:width-sweep-design} gives the cycle estimates for the other network widths.

\section{FPGA implementation}
\label{sec:fpga-implementation}

We fix the wiring of the local graph \(G_{\rm loc}\) at design time. We form connected components using only detector--detector edges. In the simulated \(Z\)-memory circuits, all edges that can flip the target logical readout (\(\lambda_e=1\)) touch the same component of \(Z\)-check detectors. The FPGA retains all internal and boundary edges of this component, including those with \(\lambda_e=0\). Each retained vertex is wired to the bit of the detector record \(s\) for its stabilizer position and time. A set bit initializes a defect at that vertex.

At \(d=5\), each of the 12 \(Z\) checks supplies six detector bits. The first compares the initial measurement with the value fixed by preparation, four compare consecutive rounds, and the last compares the final measurement with the parity of the data-qubit readouts on that check. These 72 bits initialize the local vertices. Four inter-round comparisons for each of the 12 \(X\) checks give the other 48 bits in the full record available to neural inference.

At \(d=3,5\), unmatched defects share a growth-time register. Each vertex stores a match flag and freezes its radius when matched. At \(d=7\), each vertex stores its own radius, matched-edge index, and alternating-tree role. Each retained edge has fixed endpoints, a fixed logical label \(\lambda_e\), and dedicated contact-detection logic. At \(d=5\), 265 edges join detector pairs that a single fault in the quantum circuit can flip together, and 36 link a detector to the virtual boundary \(\partial\), whose radius is zero. The positive even integer weights \(w_e\) occupy four bits at \(d=3,5\) and five at \(d=7\).

To select the next contact, the FPGA evaluates Equation~\eqref{art-eq:growth-gap} in parallel across the growth front. For each group of edges, the edge logic encodes candidates in bit masks indexed by absolute contact time at \(d=3,5\) and by growth increment \(\Delta_e\) at \(d=7\). The lowest set index across the masks gives the next time or increment. Each unmatched singleton proposes its earliest eligible edge, choosing the lowest edge index on a tie. At the next contact event, a detector pair requires mutual proposals, while a boundary match needs only its detector's proposal. All winners are committed on the same clock edge. At \(d=3,5\), a direct update takes three local cycles, one each to test for active defects, find the next contact time, and commit the matches. An extra register stage for event selection brings the total to four cycles at \(d=7\).

At \(d=7\), augmentation takes priority over attachment when no direct edge wins. Each attachment uses one of four records shared across all trees to store the inner and outer vertex indices, tree root, parent outer vertex, and edge to that parent. During augmentation the controller follows the parent links and rewrites the matched-edge indices along the path over successive cycles.

At \(d=3,5\), each commit XORs the winning edge labels into the partial parity \(b_{\rm part}\). At \(d=7\), the FPGA XORs the labels of the currently matched edges to account for revisions. It publishes \(b_{\rm part}\) on local acceptance. For a rejection admitted to neural fallback, it retains \(b_{\rm part}\), the full record \(s\), and the terminal matching features \(z\) specified in Section~\ref{sec:local-termination-handoff}.

On the neural branch, the networks in Section~\ref{sec:fpga-networks} use the retained inputs to predict whether to flip \(b_{\rm part}\). The \(d=3\) hybrid engine occupies one super logic region (SLR). While the matcher runs, the network sums each first-layer unit's detector terms and bias. At handoff it adds the matching-state terms before activation. The \(d=5,7\) networks start at handoff. At \(d=5\), two SLRs compute disjoint groups of first-layer outputs in parallel, and the SLR hosting the matcher computes the remaining layers. At \(d=7\), the convolutional network runs in its own clock domain. Three SLRs compute output groups in parallel and exchange features for later layers. The neural result returns to the local clock domain for publication.

We obtained the resource counts after routing all three designs for the \texttt{xcvu13p-\allowbreak{}fhgb2104-\allowbreak{}2-e} Virtex UltraScale+ FPGA in Vivado 2022.2. Table~\ref{tab:hardware} lists the matcher and network clock frequencies and the total resource counts, including the MicroBlaze processor and universal asynchronous receiver/transmitter (UART) used for board tests.

\begin{table}[!htb]
\centering\small
\setlength{\tabcolsep}{2.5pt}
\caption{Routed hybrid implementations. Resource counts include the hardware test interface. We report lookup tables (LUTs), configurable logic block (CLB) registers, digital signal processing (DSP) blocks, and block random-access memory (BRAM) in 36-kbit equivalents. Vertex counts refer to retained detector vertices and exclude the virtual boundary. In the frequency column, NN denotes the neural-network clock frequency and Local denotes the local sparse-matching clock frequency.}
\label{tab:hardware}
\smallskip
\begin{tabular*}{\linewidth}{@{\extracolsep{\fill}}crrrrrrrr@{}}
\toprule
\(d\) & Detectors & \shortstack[r]{\strut Vertices/\\\strut edges} & \shortstack[r]{\strut Local/NN\\\strut (MHz)} & \shortstack[r]{\strut Model\\\strut parameters} & LUTs & \shortstack[r]{\strut CLB\\\strut registers} & DSPs & BRAM\\
\midrule
3 & 24  & 16/55   & 256/256     & 205     & 8,620   & 6,107   & 0     & 16\\
5 & 120 & 72/301  & 240/240     & 84,193  & 521,469 & 366,859 & 4,864 & 16\\
7 & 336 & 192/883 & 184.615/180 & 794,725 & 770,181 & 675,801 & 6,144 & 1552.5\\
\bottomrule
\end{tabular*}
\end{table}

The hierarchical utilization report after routing separates the matcher from the network at \(d=7\). The matcher uses 75,909 LUTs, 17,087 flip-flops, one 18-kbit block RAM, and no DSP blocks. The network uses 686,160 LUTs, 640,201 flip-flops, 1,536 36-kbit block RAMs, and all 6,144 DSP blocks. The matcher thus accounts for 9.86\% of the LUTs and 2.53\% of the flip-flops in the complete routed design. The remaining resources include the control, clock-domain interfaces, and test hardware.

\section{Quantum circuits, sampling, and baseline}
\label{sec:circuits}

We generate rotated surface-code \(Z\)-memory circuits in Stim~\cite{gidney2021}, with \(d\) noisy stabilizer rounds and noisy terminal data readout. Our circuit-level noise model uses separate channels for gate, preparation, measurement, and idle faults~\cite{fowler2012}. In the benchmark, post-Clifford depolarization, reset flips, and measurement flips have probability \(p\), while data depolarization before each round has probability \(p/10\). We sweep \(p=0.001,0.002,\ldots,0.010\) at each distance. The FPGA retains the local integer weights and neural parameters selected at \(p=0.010\) throughout the sweep. The software baseline is \pym{} version 2.2.2, using floating-point weights from the decomposed detector error model at each \(p\)~\cite{pymatching,higgott2025}. At each point in the noise sweep, both decoders are scored on identical detector records and logical truth using the same sample weights.

Latency and routing are measured with \(10^5\) blocks sampled from the nominal circuit-level noise model at each operating point. The logical error estimate uses a separate importance-weighted ensemble of \(10^5\) actual FPGA inputs per point, shared by hybrid and \pym{}. The \(d=7\) points at \(p=0.001,0.002\) use supplementary sampling to reduce uncertainty. The \(d=7,\ p=0.001\) cohort uses two-stage stratified sampling without replacement from \(3\times10^7\) software-generated candidates, jointly enriching proxy-hybrid and \pym{} error events. Both estimates use the same Horvitz--Thompson weights derived from the importance and selection probabilities. Their standard errors include candidate-pool and within-stratum sampling uncertainty. The candidate count is a sampling-design parameter, not an FPGA measurement count. The other 29 points use ordinary importance-weighted means and IID standard errors. Each point in Figure~\ref{art-fig:results}(c) uses a single weighted sample. Section~\ref{sec:decoder-comparison} describes the larger samples used in the SpinalHelios comparison.

We measure the decoding latency \(T\) from the cycle in which the local engine accepts a prepared detector record to the cycle in which the hybrid result becomes valid. It includes internal handoff and result publication. Clock periods are approximately \(3.91\), \(4.17\), and \(5.42\ns\) at \(d=3,5,7\), respectively. At \(d=7\), the timer runs continuously in the local engine's clock domain while the neural stage operates at \(180\,\mathrm{MHz}\). Its completion signal is transferred back to the local domain before the timer stops, so the reported latency includes synchronization between the two domains. UART transfer and host processing are outside the measured interval. Each accuracy result refers to the final logical bit for the full \(d\)-round memory experiment.

\section{Network widths and inference-cycle estimates}
\label{sec:width-sweep-design}

Figure~\ref{art-fig:neural-width-tradeoff}(a,b) compares two network families. Detector-only networks predict the logical flip \(b\), while state-conditioned networks predict \(b\oplus b_{\rm part}\) from detectors and local matching state. All 37 networks in Table~\ref{tab:width-sweep-configurations} use 8-bit weights and hidden activations. At each distance all widths were trained on the same records and scored on the same held-out local rejections as \pym{}. The test sets contained 295,637, 39,450,865, and 1,179,724 local rejections from 2, 74, and 2 million independently sampled memory blocks at \(d=3,5,7\), respectively. For each individual accuracy we used a 95\% Wilson interval~\cite{wilson1927}. The FPGA markers in the accuracy panels identify software evaluations of the deployed checkpoints. The measured quantities in the cycle panels are hardware counts for these checkpoints.

\begin{table}[!htb]
\centering\small
\setlength{\tabcolsep}{3.5pt}
\caption{Network configurations in Figure~\ref{art-fig:neural-width-tradeoff}, sorted by parameter count within each family. Widths give \(F\), \((F,H)\), and \((C,F,H)\) at \(d=3,5,7\), respectively. Bold cycle counts are FPGA measurements. The other counts are estimates.}
\label{tab:width-sweep-configurations}
\smallskip
\begin{tabular*}{\linewidth}{@{\extracolsep{\fill}}crrr@{\hspace{1.8em}}rrr@{}}
\toprule
& \multicolumn{3}{c}{Detector + local} & \multicolumn{3}{c}{Detector only}\\
\cmidrule(lr){2-4}\cmidrule(l){5-7}
\(d\) & Widths & Parameters & Cycles & Widths & Parameters & Cycles\\
\midrule
\multirow{5}{*}{\(3\)} & \(6\) & 205 & \textbf{4} & \(8\) & 209 & 5\\
 & \(12\) & 409 & 7 & \(16\) & 417 & 8\\
 & \(24\) & 817 & 9 & \(32\) & 833 & 10\\
 & \(96\) & 3,265 & 21 & \(64\) & 1,665 & 14\\
 &  &  &  & \(128\) & 3,329 & 22\\
\midrule
\multirow{8}{*}{\(5\)} & \((128,48)\) & 84,193 & \textbf{56} & \((512,44)\) & 84,569 & 56\\
 & \((256,96)\) & 180,673 & 74 & \((768,66)\) & 143,749 & 71\\
 & \((512,192)\) & 410,497 & 112 & \((1024,88)\) & 214,193 & 77\\
 & \((1024,384)\) & 1,017,601 & 212 & \((1536,132)\) & 388,873 & 105\\
 & \((2048,768)\) & 2,821,633 & 524 & \((2048,176)\) & 608,609 & 141\\
 &  &  &  & \((4096,352)\) & 1,938,113 & 365\\
 &  &  &  & \((6144,528)\) & 3,988,513 & 717\\
 &  &  &  & \((7680,660)\) & 5,999,401 & 1,065\\
\midrule
\multirow{9}{*}{\(7\)} & \((12,384,192)\) & 794,725 & \textbf{258} & \((21,336,336)\) & 793,150 & 249\\
 & \((18,576,288)\) & 1,579,159 & 386 & \((30,384,384)\) & 1,164,943 & 278\\
 & \((24,768,384)\) & 2,621,641 & 456 & \((42,480,480)\) & 1,917,307 & 450\\
 & \((36,1152,576)\) & 5,480,749 & 762 & \((60,672,672)\) & 3,716,509 & 573\\
 & \((48,1536,768)\) & 9,372,049 & 1,116 & \((84,768,768)\) & 5,575,669 & 712\\
 & \((72,2304,1152)\) & 20,251,225 & 2,112 & \((108,960,960)\) & 8,813,005 & 1,153\\
 &  &  &  & \((144,1152,1152)\) & 13,673,233 & 1,453\\
 &  &  &  & \((288,2304,2304)\) & 53,888,545 & 4,930\\
 &  &  &  & \((624,4992,4992)\) & 250,943,473 & 21,443\\
\bottomrule
\end{tabular*}
\end{table}

We denote the width of the first dense layer by \(F\) and, at \(d=5,7\), the width of the final hidden layer by \(H\). At \(d=3\), one hidden layer gives \(n\to F\to1\), with \(n=32\) inputs for the state-conditioned network and 24 for detectors alone. At \(d=5\), the layers are \(n\to F\to H\to1\), with \(n=608\) and 120 in the same order. Hidden layers use ReLU, and a calibrated threshold maps the scalar readout to a bit.

At \(d=7\), a stride-one \(3\times3\) convolution with one-cell zero padding maps \(J\) input planes to \(C\) output planes on the \(8\times8\) grid. After ReLU its \(64C\) outputs are concatenated with a bypass. For detectors alone, \(J=8\) and 336 raw bits bypass the convolution, giving \(n=64C+336\). With local state, \(J=66\) and \(n=64C+704\), including 336 detector bits, 336 cumulative parities, eight global features, and 24 padding zeros on the bypass (Section~\ref{sec:fpga-networks}). Both families then apply an \(n\to F\) dense layer, an \(F\to F\) residual block with an identity skip, an \(F\to H\) hidden layer, and an \(H\to1\) readout. Including biases, a dense layer from \(a\) inputs to \(o\) outputs contributes \((a+1)o\) parameters and the convolution contributes \((9J+1)C\).

We measured inference time from local rejection at \(d=3,5\) and within the neural clock domain at \(d=7\). The deployed state-conditioned networks took 4, 56, and 258 cycles at 256, 240, and 180~MHz for \(d=3,5,7\), respectively. The detector-only inference schedules start at raw input capture. The estimates keep the total DSP budget and neural clock fixed at each distance, with the allocation to individual layers specified below. They assume sufficient on-chip weight storage and bandwidth to issue the scheduled products without stalls. The fit and achievable clock frequency of the wider networks would require separate placement and routing. A count of \(T\) cycles corresponds to \(1000T/\nu\) nanoseconds for a neural clock frequency \(\nu\) in MHz.

At \(d=3\), both network families use lookup tables for arithmetic and consume no DSP blocks. Let \(m\) denote the number of hidden units processed in parallel and \(T_{\rm first}\) the time in cycles for one such group. The state-conditioned FPGA implementation uses \((m,T_{\rm first})=(6,4)\). It computes the detector contribution to the first layer while local matching runs, so its four-cycle measurement starts at local rejection. For wider networks the estimate assumes that these partial sums arrive in groups of six, one group per cycle. For the detector-only inference schedule, \((m,T_{\rm first})=(8,5)\) and timing starts at raw input capture. For \(k=\lceil F/m\rceil\) groups, the inference schedule gives
\[
T_3=T_{\rm first}+(k-1)+2\times\mathbf{1}[k>1].
\]
Here \(\lceil x\rceil\) is the smallest integer at least \(x\), and \(\mathbf{1}[\cdot]\) equals one when its condition holds and zero otherwise. Each additional group adds one cycle. Reusing the same lanes for multiple groups incurs two further cycles. Thus the 12-unit state-conditioned network requires an estimated 7 cycles, and the 16-unit detector-only network requires 8.

\begin{table}[!htb]
\centering\small
\setlength{\tabcolsep}{3.5pt}
\caption{Inference schedule parameters for the \(d=5\) networks. Widened state-conditioned networks reuse all \(22\times128=2{,}816\) DSP blocks in region \(A\) for the second dense layer.}
\label{tab:width-d5-schedule}
\smallskip
\begin{tabular*}{\linewidth}{@{\extracolsep{\fill}}lcccccc@{}}
\toprule
Network & \((o_A,o_B)\) & \((P_A,P_B)\) & \((V,\ell)\) & \((P_2,t_2)\) & \(\delta\) & \(L\)\\
\midrule
Detector + local, deployed & \((F/2,F/2)\) & \((32,32)\) & \((64,3)\) & \((24,32)\) & 0 & 48\\
Detector + local, wider    & \((F/2,F/2)\) & \((32,32)\) & \((64,3)\) & \((22,128)\) & 1 & 48\\
Detector only              & \((5F/8,3F/8)\) & \((44,32)\) & \((192,4)\) & \((22,128)\) & 1 & 44\\
\bottomrule
\end{tabular*}
\end{table}

At \(d=5\), two super logic regions (SLRs) compute disjoint groups of first-layer outputs in parallel. Region \(A\) contains 2,816 DSP blocks and region \(B\) contains 2,048. For a dense layer with \(n\) inputs and \(o\) outputs, let \(P\) be the number of output pairs calculated in parallel and \(t\) the number of dot-product terms per output issued per cycle. Each DSP multiplies a shared input activation by two packed 8-bit weights for two distinct outputs. The dense-layer latency in cycles is
\begin{equation}
D(n,o;P,t)=\left\lceil\frac{n}{t}\right\rceil
            \left\lceil\frac{o}{2P}\right\rceil+\log_2 t+6 .
\label{eq:width-dense-clocks}
\end{equation}
The first factor counts groups of input products and the second counts groups of outputs. The reduction tree and the fixed pipeline stages contribute the final \(\log_2t+6\) cycles once per layer.

Table~\ref{tab:width-d5-schedule} gives the number of first-layer outputs \(o_A,o_B\) and parallel output pairs \(P_A,P_B\) in each region. Both regions use 64 terms per output per cycle in this layer. Region \(B\) returns its outputs to \(A\) in packets of up to \(V\) activations, with a first-packet delay of \(\ell\) cycles followed by one packet per cycle. Region \(A\) computes the entire second layer with \(P_2\) output pairs and \(t_2\) terms per output. Switching to that layer costs \(\delta\) extra cycles. The scalar readout processes \(L\) products in parallel.

\begin{samepage}
With the input registered at cycle zero, regions \(A\) and \(B\) start the first dense layer at cycles 2 and 5. Let \(A_1\) be the completion cycle in \(A\), \(R_1\) the arrival cycle of the final packet from \(B\), and \(S_2,E_2\) the start and end cycles of the second layer. The scalar readout requires \(q=\lceil H/L\rceil\) groups. The decision is registered at cycle \(T_5\), given by
\begin{equation}
\begin{aligned}
A_1 &= 2+D(n,o_A;P_A,64),\\
R_1 &= 5+D(n,o_B;P_B,64)+\ell+\lceil o_B/V\rceil-1,\\
S_2 &= \max(A_1,R_1)+1+\delta,\\
E_2 &= S_2+D(F,H;P_2,t_2),\\
T_5 &= E_2+4+\lceil\log_2 L\rceil+(q-1)+\mathbf{1}[q>1].
\end{aligned}
\label{eq:width-five-clocks}
\end{equation}
\end{samepage}
For example, the state-conditioned model with \((F,H)=(256,96)\) finishes its local first-layer outputs at cycle 34 and receives the last remote packet at cycle 41. The second layer runs from cycle 43 to 62. The scalar readout and decision take 12 further cycles, giving the 74-cycle point in Figure~\ref{art-fig:neural-width-tradeoff}.

At \(d=7\), three SLRs share the convolutional and dense computations equally, each using 2,048 DSP blocks. Within one region, 64 parallel output pairs each process 32 terms per cycle. For the convolution, the 64 pairs cover the 64 spatial positions simultaneously and handle two output channels at a time. For dense layers they process up to 128 output units per group. Write \(c=C/3\), \(f=F/3\), and \(h=H/3\) for the local widths, and \(w_f=\lceil f/128\rceil\), \(w_h=\lceil h/128\rceil\) for the numbers of dense output groups. With \(J\) input planes and \(n\) first-layer dense inputs, let \(I_{\rm conv}\) and \(I_{\rm dense}\) count cycles issuing convolutional and dense products, and \(I_{\rm link}\) cycles transferring features between regions. They are
\begin{equation}
\begin{aligned}
I_{\rm conv} &= \lceil 9J/32\rceil\,\lceil c/2\rceil,\\
I_{\rm dense} &= \lceil n/32\rceil w_f
       +\lceil F/32\rceil w_f\\
       &\quad{}+\lceil F/32\rceil w_h+\lceil h/32\rceil,\\
I_{\rm link} &= \lceil 64c/32\rceil+2\lceil f/32\rceil .
\end{aligned}
\label{eq:width-seven-clocks}
\end{equation}
The four dense terms count, in order, the first dense layer, the residual block, the last hidden layer, and the local contribution to the scalar output. Each inter-region packet carries 32 one-byte activations. The link terms count the packets per region for the convolutional map and for the two exchanges of dense features.

Adding a width-independent overhead \(\kappa\) gives \(T_7=I_{\rm conv}+I_{\rm dense}+I_{\rm link}+\kappa\). For the deployed state-conditioned network the three width-dependent terms are 38, 72, and 16 cycles. Subtracting their sum from the measured 258 neural cycles fixes \(\kappa=132\) for the state-conditioned width estimates. The detector-only inference schedule uses 124 fixed pipeline and control cycles plus a 12-cycle timing allowance, giving \(\kappa=136\). For its smallest model, \((C,F,H)=(21,336,336)\), the estimate is \(12+79+22+136=249\) cycles. The measured 258-cycle point uses the 180~MHz neural clock. The complete handoff at this distance also crosses clock domains and takes 280 or 281 local-clock cycles from rejection to publication.

\section{Paired ablation of the matching-state inputs}
\label{sec:matching-state-ablation}

The paired ablation in Figure~\ref{art-fig:neural-width-tradeoff}(c) measures the accuracy gain from matching features beyond the detector record and partial logical parity \(b_{\rm part}\). For each of three initialization seeds (1103, 2207, and 3301) and each distance, we trained two networks with the deployed architecture. We trained these pairs separately from the networks used for the FPGA measurements. One network received the full feature vector. In the other, the extra matching-state inputs were set to zero throughout training and inference. The parameter counts in both arms were 205, 84,193, and 794,725 at \(d=3,5,7\), respectively. The retained training sets comprised \(10^8\), \(10^8\), and \(2\times10^8\) locally rejected records from the same circuit-level noise model at \(p=0.010\), including noisy stabilizer measurements and terminal readout.

Within each pair we matched the initial weights, 8-bit weight and activation quantization settings and scales, minibatch sequence, learning rate at each update, and step at which weights were frozen. Both networks learned \(b\oplus b_{\rm part}\) and combined their thresholded score with \(b_{\rm part}\) using Equation~\eqref{art-eq:decision}. We fitted a separate threshold for each network by the same rule on a common calibration set. Weights and thresholds were frozen before scoring the fixed test and confirmation sets. We report the last completed training stage at each distance. At \(d=3,5\), the time budget expired before the prescribed convergence criterion was met.

\begin{table}[!htb]
\centering\small
\setlength{\tabcolsep}{3.5pt}
\caption{Matching-state ablation on local rejections at \(p=0.010\), averaged over three paired training seeds. Gains are full minus masked accuracy. SD is the between-seed standard deviation and CI the paired confidence interval over records.}
\label{tab:paired-state-ablation}
\smallskip
\begin{tabular*}{\linewidth}{@{\extracolsep{\fill}}clrrrcc@{}}
\toprule
& & & \multicolumn{2}{c}{Accuracy (\%)} & \multicolumn{2}{c}{Gain (percentage points)}\\
\cmidrule(lr){4-5}\cmidrule(l){6-7}
\(d\) & Sample & Records & Masked & Full & Mean \(\pm\) seed SD & Paired 95\% CI\\
\midrule
3 & Test & 295,637 & 78.378 & 83.208 & \(4.830\pm0.460\) & \([4.726,\,4.934]\)\\
 & Confirmation & 148,351 & 78.432 & 83.179 & \(4.747\pm0.578\) & \([4.600,\,4.893]\)\\
\addlinespace[2pt]
5 & Test & 1,065,842 & 88.690 & 90.074 & \(1.385\pm0.230\) & \([1.346,\,1.424]\)\\
 & Confirmation & 533,385 & 88.716 & 90.035 & \(1.319\pm0.242\) & \([1.264,\,1.374]\)\\
\addlinespace[2pt]
7 & Test & 1,179,724 & 87.105 & 91.119 & \(4.013\pm0.287\) & \([3.967,\,4.060]\)\\
 & Confirmation & 1,180,909 & 87.118 & 91.061 & \(3.943\pm0.268\) & \([3.897,\,3.990]\)\\
\bottomrule
\end{tabular*}
\end{table}

The mask preserved the detector inputs and \(b_{\rm part}\) at every distance. The remaining entries depended on the network architecture.
\begin{itemize}
\setlength{\itemsep}{1pt}
\item At \(d=3\), both networks received the 24 detector bits and \(b_{\rm part}\). The seven inputs set to zero were growth time, elapsed local cycles, four spatial-group parities of unmatched defects, and one matched flag.
\item At \(d=5\), both networks retained 120 detector bits, 120 cumulative detector parities, \(b_{\rm part}\), and the constant inputs. The mask zeroed five fields at each of 72 retained vertices (360 entries in total) and five global fields describing rejection or search progress.
\item At \(d=7\), both networks retained eight detector planes, eight cumulative-parity planes, the two fixed geometry planes, the common detector and parity inputs on the bypass, \(b_{\rm part}\), and the constants. The mask zeroed the 48 matching-state planes (zero-based channels 16 through 63) and five matching-state fields in the global context.
\end{itemize}
Both arms therefore had the same input dimensions and output rule. The detector-only networks in Figure~\ref{art-fig:neural-width-tradeoff}(a,b) constitute a separate comparison in which raw detector bits alone are used to predict \(b\) directly.

We measured logical-bit accuracy for each pair on the primary test set and an independently sampled confirmation set (Table~\ref{tab:paired-state-ablation}). Within each set all six networks saw identical records. At \(d=5\) the ablation used the original 1,065,842 test rejections, while the width sweep used the expanded set of 39,450,865.

For record \(i\) and seed \(j\), let \(h_{ij}\) be the full minus masked difference in correctness, with a correct logical bit scored as one and an error as zero. Averaging over the three seeds gives \(h_i\). For \(N\) records the gain in percentage points is \(100\bar h\) with paired 95\% interval \(100(\bar h\pm1.96\,s_h/\sqrt{N})\), where \(s_h\) is the sample standard deviation across records. The interval conditions on the three fitted pairs. The sample standard deviation of their three gains measures between-seed variation.

\section{Comparison with SpinalHelios and Micro Blossom}
\label{sec:decoder-comparison}

Figure~\ref{art-fig:decoder-comparison} of the main text combines two experiments at \(p=0.001\). Table~\ref{tab:helios-board} uses the deployed FPGA bitstreams and the \(Z\)-memory circuits described in Section~\ref{sec:circuits}. Table~\ref{tab:micro-blossom-comparison} uses a different gate order, circuit-level noise model, matching graph, and network weights. The hybrid results in the two tables therefore refer to different configurations.

For the first comparison, we ported SpinalHelios, the RISC-Q implementation of the Helios Union--Find decoder~\cite{liyanage2024,liu2026riscq}, to the VU13P FPGA used for the hybrid decoder. We adapted its decoding graph to the \(Z\)-memory circuits of Section~\ref{sec:circuits}. A single fault in the quantum circuit can produce detection events at different \(Z\) checks in consecutive layers. We connected the corresponding detector vertices by a diagonal edge and mapped each such edge to the associated data-qubit correction. Since state preparation fixes the expected initial \(Z\)-stabilizer outcomes, we do not allow error chains to terminate at the initial time boundary. We assigned equal weights to all edges. We configured SpinalHelios to process the \(d+1\) layers of \(Z\)-check detectors generated by the simulated \(Z\)-memory circuits. The hybrid fallback additionally receives the \(X\)-check history.

The hybrid timer runs from acceptance of the full record to publication of the logical bit. The SpinalHelios timer starts when the last detector layer is accepted and stops when the first valid correction matrix is available. For logical scoring we take the parity of column zero of this matrix. Both timers exclude host and UART transfers.

We measured each implementation on \(10^5\) timing records per distance. The hybrid used direct sampling. SpinalHelios used a separate sample generated with the same \(Z\)-memory circuit and circuit-level noise model. At \(d=3\), the four \(Z\) checks and four detector layers give 16 bits. The FPGA measurements covered all \(2^{16}\) possible records. We averaged SpinalHelios cycle counts over their exact distribution and computed \(P_{\rm L}\) using their joint distribution with the logical label. At \(d=5,7\), both SpinalHelios estimates used 50 independent groups of 2,000 importance-weighted records. We computed the 95\% intervals from the variation among groups using Student's \(t\) distribution with 49 degrees of freedom.

For the hybrid \(P_{\rm L}\) at \(d=3,5\), we pooled ten batches of \(10^5\) records and reweighted them using an equal mixture of their sampling distributions. This reduces sampling uncertainty and accounts for the small differences from Figure~\ref{art-fig:results}(c), which uses one paired batch per point. At \(d=7\) the table and figure use identical hybrid records. At each distance, the latency ratio is the SpinalHelios mean divided by the hybrid mean. These ratios were 4.54, 4.32, and 1.70 at \(d=3,5,7\), respectively. The corresponding reductions in \(P_{\rm L}\), relative to SpinalHelios, were 29.0\%, 60.4\%, and 69.6\%.

\begin{table}[!htb]
\centering\small
\setlength{\tabcolsep}{3.5pt}
\caption{FPGA measurements on the VU13P using detector records from the \(Z\)-memory circuits described in Section~\ref{sec:circuits} at \(p=0.001\). Times and cycle counts refer to each decoder's internal timer. The last column gives logical errors per million blocks. Uncertainties are half-widths of pointwise 95\% confidence intervals. At \(d=3\) we averaged the SpinalHelios results over the exact distribution of all \(2^{16}\) possible \(Z\)-detector records.}
\label{tab:helios-board}
\smallskip
\begin{tabular*}{\linewidth}{@{\extracolsep{\fill}}clrrrr@{}}
\toprule
\(d\) & Decoder & Clock (MHz) & Mean cycles & Latency (ns) & \(10^6 P_{\rm L}\)\\
\midrule
3 & Hybrid & 256.000 & 2.299 & \(8.980\pm0.024\) & \(469.29\pm8.00\)\\
  & SpinalHelios & 335.484 & 13.673 & \(40.756\) & \(660.60\)\\
\addlinespace[3pt]
5 & Hybrid & 240.000 & 4.451 & \(18.544\pm0.219\) & \(56.95\pm5.68\)\\
  & SpinalHelios & 195.122 & 15.618 & \(80.041\pm0.029\) & \(143.74\pm1.36\)\\
\addlinespace[3pt]
7 & Hybrid & 184.615 & 10.904 & \(59.064\pm1.056\) & \(6.41\pm0.44\)\\
  & SpinalHelios & 183.607 & 18.459 & \(100.536\pm0.068\) & \(21.10\pm0.23\)\\
\bottomrule
\end{tabular*}
\end{table}

For the comparison with Micro Blossom, we reproduced the controlled-NOT gate order and fault locations of its benchmark~\cite{wu2025,microblossom2025artifact}. Each two-qubit gate is followed by two-qubit depolarization with probability \(p\). Data qubits undergo depolarization with probability \(p\) at the start of each round and after the final controlled-NOT layer. Ancilla readout flips occur with probability \(p\). We used \(d\) noisy rounds and an ideal final readout for both the hybrid decoder and \pym{}. The archived Micro Blossom experiment used \(d-1\) noisy rounds and an ideal final readout.

We adapted the matching graphs and computed their edge weights at \(p=0.001\). We trained the three neural networks at \(p=0.010\). Only the \(d=5\) network received further training at \(p=0.001\), using 15 quantization-aware updates on 37,500 local rejections. Its architecture and threshold remained fixed. We froze the weights before scoring the independent test records. The thresholds for the adapted networks were \(-34,37,-13\) in integer units at \(d=3,5,7\), respectively.

For each distance we replayed \(10^5\) directly sampled records in register-transfer-level (RTL) simulation, including the clock-domain handoffs. We converted cycles to time at the frequencies in Table~\ref{tab:hardware}. The adapted designs were not placed and routed again. The intervals for the hybrid estimates quantify sampling uncertainty at these frequencies.

\begin{table}[!htb]
\centering\small
\setlength{\tabcolsep}{3.5pt}
\caption{Results for the Micro Blossom gate schedule at \(p=0.001\). The Stream and Batch columns report Micro Blossom latencies from the VMK180 measurements archived by Wu et al.~\cite{wu2025,microblossom2025artifact}. Hybrid times are RTL estimates at the original FPGA clock frequencies. The error probabilities compare the retrained hybrid with floating-point \pym{} on identical records. Uncertainties are half-widths of pointwise 95\% confidence intervals for sampling error.}
\label{tab:micro-blossom-comparison}
\smallskip
\begin{tabular*}{\linewidth}{@{\extracolsep{\fill}}crrrrr@{}}
\toprule
& \multicolumn{3}{c}{Mean latency (ns)} & \multicolumn{2}{c}{\(10^6 P_{\rm L}\)}\\
\cmidrule(lr){2-4}\cmidrule(lr){5-6}
\(d\) & Hybrid (RTL) & Stream & Batch & Hybrid & \pym{}\\
\midrule
3 & \(8.810\pm0.021\) & 162.053 & 163.128 & \(551.32\pm0.54\) & \(565.38\pm0.06\)\\
5 & \(16.038\pm0.164\) & 194.875 & 214.009 & \(97.07\pm0.57\) & \(100.95\pm0.42\)\\
7 & \(59.901\pm1.090\) & 282.012 & 369.896 & \(11.52\pm0.21\) & \(13.67\pm0.24\)\\
\bottomrule
\end{tabular*}
\end{table}

Micro Blossom can process earlier layers before the last layer arrives. Its timer starts at the scheduled availability of the last layer in streaming mode and of the full preloaded block in batch mode. Both intervals include processor--accelerator communication. The streaming means are \(18.39\), \(12.15\), and \(4.71\) times the estimated hybrid means for \(d=3,5,7\), respectively. The corresponding batch ratios are \(18.52\), \(13.34\), and \(6.18\).

The same archive reports the streaming latency over a range of noise strengths with the same gate schedule~\cite{microblossom2025artifact}. The values are collected in \texttt{data/micro\_blossom\_vs\_p.csv}, converted from the archived files without modification. At the lowest archived noise strength, \(p=3.98\times10^{-5}\), the mean streaming latencies are \(159.5\), \(177.9\), and \(225.0\ns\) at \(d=3,5,7\), which is \(98.5\%\), \(91.3\%\), and \(79.8\%\) of the values at \(p=0.001\). Main-text Figure~\ref{art-fig:decoder-comparison}(b) shows both sets of values. Each mean is taken over 100,014 samples.

We evaluated the adapted hybrid and floating-point minimum-weight perfect matching in \pym{} 2.2.2~\cite{pymatching,higgott2025} on identical records, logical labels, and importance weights. Each estimate used 50 independent stratified samples of 2,000 records, separate from the timing inputs. We used the variation among the 50 estimates and Student's \(t\) distribution with 49 degrees of freedom for the intervals. Relative to \pym{}, the adapted hybrid reduced \(P_{\rm L}\) by \(2.49\%\), \(3.84\%\), and \(15.72\%\) at \(d=3,5,7\), respectively. These accuracy data compare the hybrid with the software reference. The archived Micro Blossom results in the table are timing measurements only.

\section{Decoding latency and logical errors by branch}
\label{sec:branch-statistics}

\begin{figure}[!htb]
\centering
\includegraphics[width=\linewidth]{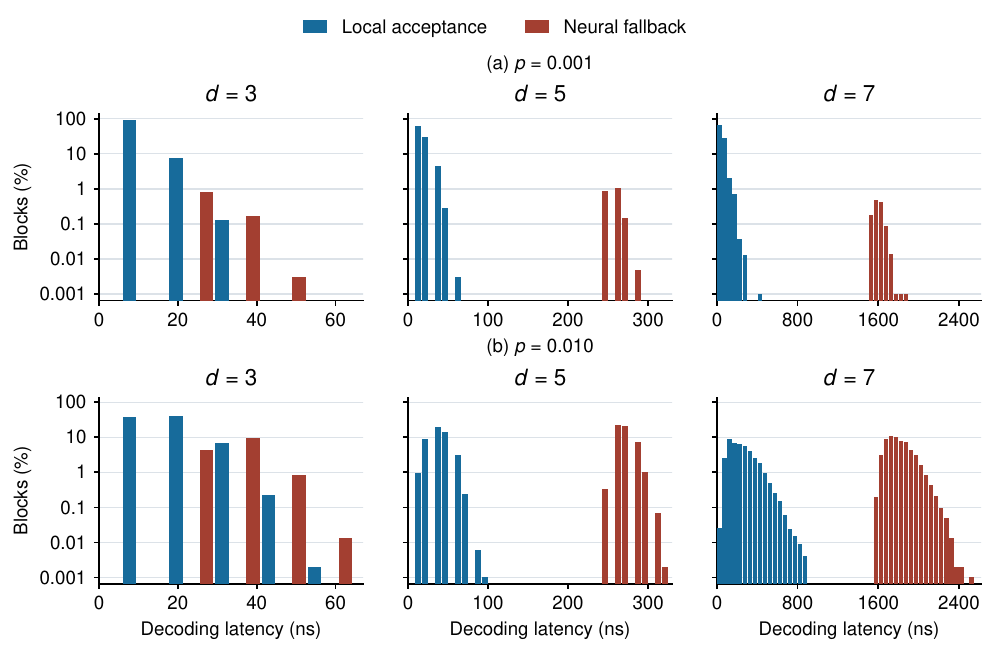}
\caption{\textbf{Measured decoding latency distributions.} Each panel shows \(10^5\) directly sampled blocks. Bars represent individual timer values at \(d=3\), two-cycle bins (8.33~ns) at \(d=5\), and 50~ns bins at \(d=7\). The vertical axis shows the percentage of all blocks in the bin on a logarithmic scale.}
\label{fig:full-latency}
\end{figure}

We used the FPGA branch flag to separate locally accepted and rejected records. For each group, we computed the mean latency from the total timer counts before binning. Both means include the time spent in LSM. Only the rejected records include the additional time between rejection and publication of the neural decision. Table~\ref{tab:branch-latency} gives the values used in Equation~\eqref{art-eq:mixture} of the main text. Figure~\ref{fig:full-latency} shows the two endpoint distributions at each code distance.

\begin{table}[!htb]
\centering\small
\setlength{\tabcolsep}{3.5pt}
\caption{Measured FPGA decoding latency in nanoseconds. The fallback fraction \(q\) is expressed as a percentage. \(\overline T_{\rm A}\) and \(\overline T_{\rm R}\) are conditional means for local acceptance and rejection, respectively. P99 is the 99th percentile across all \(10^5\) blocks in each row.}
\label{tab:branch-latency}
\smallskip
\begin{tabular*}{\linewidth}{@{\extracolsep{\fill}}ccrrrrr@{}}
\toprule
\(p\) & \(d\) & \(q\) (\%) & \(\overline T_{\rm A}\) & \(\overline T_{\rm R}\) & Overall mean & P99\\
\midrule
0.001 & 3 & 0.999 & 8.77 & 29.35 & 8.98 & 27.34\\
      & 5 & 2.108 & 13.47 & 254.13 & 18.54 & 258.33\\
      & 7 & 1.185 & 40.63 & 1,596.20 & 59.06 & 1,565.42\\
\addlinespace[2pt]
0.010 & 3 & 14.839 & 15.18 & 36.31 & 18.31 & 42.97\\
      & 5 & 53.178 & 36.05 & 267.65 & 159.21 & 295.83\\
      & 7 & 59.045 & 233.89 & 1,798.24 & 1,157.56 & 2,085.42\\
\bottomrule
\end{tabular*}
\end{table}

At \(p=0.001\), the observed maximum latencies across the \(10^5\) measured blocks were \(50.78\), \(283.33\), and \(1{,}857.92\ns\) at \(d=3,5,7\), respectively (at \(d=7\), locally accepted blocks took at most \(427.92\ns\) and rejected blocks spanned \(1{,}543.75\)--\(1{,}857.92\ns\)). At \(p=0.010\), the corresponding observed maxima were \(62.50\), \(320.83\), and \(2{,}545.83\ns\).

At \(p=0.001\), the local graph contained no defects in 91.0\%, 62.8\%, and 27.0\% of records for \(d=3,5,7\), respectively. Only 86.2\%, 47.0\%, and 11.7\% of the corresponding full detector records were empty. Conditioning on at least one local defect gave mean latencies of \(20.8\), \(35.8\), and \(76.9\ns\), including neural fallback. For example, at \(d=7\) the 100,000 timing records included 26,951 locally empty blocks and 1,185 local rejections. Among locally nonempty blocks the acceptance fraction was \(1-1185/(100000-26951)=98.38\%\).

To estimate the fraction of logical errors on locally rejected blocks, we used the weighted samples at \(p=0.001\) from Figure~\ref{art-fig:results}(c) of the main text. These samples were independent of the timing records. Let \(R_i=1\) if the FPGA routed record \(i\) to the network and \(R_i=0\) otherwise. For decoder \(j\), define \(E_{ij}=\mathbf{1}[\hat b_{ij}\ne b_i]\). The flag \(R_i\) is the same for both decoders. We use it to partition the records on which \pym{} is evaluated. With the sampling weights \(w_i^{\rm samp}\) of Section~\ref{sec:circuits}, the fraction of decoder \(j\)'s errors on this subset is estimated by
\begin{equation}
 \widehat f_j=
 \frac{\sum_i w_i^{\rm samp}R_iE_{ij}}{\sum_i w_i^{\rm samp} E_{ij}} .
 \label{eq:error-share}
\end{equation}
The denominator sums all logical errors of decoder \(j\). Thus \(f_j=\Pr(R=1\mid E_j=1)\) is distinct from the probability of a logical error given rejection. It is also distinct from the fraction of \pym{} errors corrected by the network.

For each decoder we applied the delta method to the paired numerator and denominator. We applied the sampling procedure of Section~\ref{sec:circuits} to \(E_{ij}(R_i-\widehat f_j)\) and divided the standard error of its weighted mean by the estimated \(P_{\rm L}\). At \(d=7\) we verified that every observed error of either decoder belonged to a stratum sampled in full. The within-stratum selection term was consequently zero for these contributions. The variance from the original candidate pool remains included. The resulting intervals in Table~\ref{tab:branch-errors} quantify sampling uncertainty for the fixed decoders.

\begin{table}[!htb]
\centering\small
\setlength{\tabcolsep}{4pt}
\caption{Fraction of logical errors on locally rejected records at \(p=0.001\) (Figure~\ref{art-fig:latency-distributions}(b) of the main text). The first two numerical columns give all errors and errors on locally rejected records per million memory blocks, respectively. The last column gives the second count divided by the first, with \(1.96\) standard errors in percentage points.}
\label{tab:branch-errors}
\smallskip
\begin{tabular*}{\linewidth}{@{\extracolsep{\fill}}clrrr@{}}
\toprule
\(d\)& Decoder & All errors & On rejections & Share (\%)\\
\midrule
3 & Hybrid     & 469.15 & 245.72 & \(52.4\pm2.9\)\\
  & \pym{}     & 496.40 & 275.29 & \(55.5\pm2.8\)\\
\addlinespace[2pt]
5 & Hybrid     & 50.24  & 43.30  & \(86.2\pm10.7\)\\
  & \pym{}     & 56.34  & 49.40  & \(87.7\pm9.7\)\\
\addlinespace[2pt]
7 & Hybrid     & 6.41   & 4.60   & \(71.7\pm3.4\)\\
  & \pym{}     & 6.92   & 5.52   & \(79.7\pm2.6\)\\
\bottomrule
\end{tabular*}
\end{table}

Table~\ref{tab:endpoint-ler} reports the logical error probabilities at both ends of the noise sweep in Figure~\ref{art-fig:results}(c). These comparisons use the records and fixed FPGA configuration of Section~\ref{sec:circuits}. Each pair shares the detector records, reference logical bits, and sample weights.

\begin{table}[!htb]
\centering\small
\setlength{\tabcolsep}{4pt}
\caption{Logical error probability per memory block for the deployed decoder and \pym{}. Uncertainties denote \(1.96\) standard errors.}
\label{tab:endpoint-ler}
\smallskip
\begin{tabular*}{\linewidth}{@{\extracolsep{\fill}}ccll@{}}
\toprule
\(p\)& \(d\) & Hybrid & \pym{}\\
\midrule
0.001 & 3 & \((4.69\pm0.27)\times10^{-4}\) & \((4.96\pm0.28)\times10^{-4}\)\\
      & 5 & \((5.02\pm1.30)\times10^{-5}\) & \((5.63\pm1.48)\times10^{-5}\)\\
      & 7 & \((6.41\pm0.44)\times10^{-6}\) & \((6.92\pm0.42)\times10^{-6}\)\\
\addlinespace[2pt]
0.010 & 3 & \((4.04\pm0.09)\times10^{-2}\) & \((4.05\pm0.09)\times10^{-2}\)\\
      & 5 & \((5.57\pm0.13)\times10^{-2}\) & \((5.00\pm0.12)\times10^{-2}\)\\
      & 7 & \((6.09\pm0.15)\times10^{-2}\) & \((5.77\pm0.14)\times10^{-2}\)\\
\bottomrule
\end{tabular*}
\end{table}

\FloatBarrier

\bibliographystyle{unsrtnat}
\bibliography{references}